\documentclass[12pt]{article}

\usepackage{amsmath}
\usepackage{amssymb}
\usepackage{times}
\usepackage{graphicx}
\usepackage{subcaption}
\usepackage{placeins}
\usepackage{float}
\usepackage{xcolor}
\usepackage[numbers,sort&compress]{natbib}
\usepackage[
  a4paper,
  left=25mm,
  right=25mm,
  top=25mm,
  bottom=25mm,
  includeheadfoot
]{geometry}
\usepackage[
  colorlinks=true,
  linkcolor=blue,
  citecolor=blue,
  urlcolor=blue,
  linktocpage=true
]{hyperref}

\makeatletter
\renewcommand\section{\@startsection{section}{1}{\z@}{-3.5ex}{2.3ex}{\normalfont\Large\bfseries}}
\renewcommand\subsection{\@startsection{subsection}{2}{\z@}{-3.25ex}{1.5ex}{\normalfont\large\bfseries}}
\makeatother
\numberwithin{equation}{section}

\newcommand{\be}{\begin{equation}\begin{aligned}}
\newcommand{\ee}{\end{aligned}\end{equation}}

\newcommand{\eq}[1]{\eqref{#1}}
\newcommand{\la}[1]{\label{#1}}

\let\oldthebibliography\thebibliography
\let\endoldthebibliography\endthebibliography
\renewenvironment{thebibliography}[1]{%
  \oldthebibliography{#1}%
  \setlength{\itemsep}{0pt}%
  \setlength{\parsep}{0pt}%
  \setlength{\parskip}{0pt}%
  \small
}{%
  \endoldthebibliography
}

\definecolor{JournalBlue}{RGB}{0,70,180}
\hypersetup{colorlinks=true,citecolor=JournalBlue,linkcolor=JournalBlue,urlcolor=JournalBlue}
\newcommand{\JournalRef}[5]{%
  \href{https://doi.org/#5}{\textcolor{JournalBlue}{#1 \textbf{#2}, #3 (#4)}}%
}
\newcommand{\ArxivRef}[2][]{%
  \href{https://arxiv.org/abs/#2}{\textcolor{black}{arXiv #2\if\relax\detokenize{#1}\relax\else\space[#1]\fi}}%
}

\begin{document}
\hypersetup{pageanchor=false}


\newcommand{\nc}{\newcommand}
\newcommand{\rnc}{\renewcommand}


\newcommand{\tcb}{\textcolor{blue}}
\DeclareRobustCommand{\tcr}[1]{#1}
\newcommand{\tcg}{\textcolor{green}}




\def\app#1{Appendix \ref{#1}}
\newcommand{\Eqref}[1]{Eq.~\eqref{#1}}
\newcommand{\Figref}[1]{Fig.~\ref{#1}}
\newcommand{\Figsubref}[2]{Fig.~\ref{#1}(#2)}
\newenvironment{revblock}{\color{red}}{}


\begin{titlepage}

\hfill\parbox{2cm} { }

\hspace{13cm} 
 
\vspace{2cm}

\begin{center}
\centering
{\Large \bf Radially twisted black brane}

\vskip 1. cm
{Chanyong Park$^{a}$\footnote{e-mail cyong21@gist.ac.kr} and Jaehyeok Huh$^{a}$\footnote{e-mail gj$\_$wogur@gm.gist.ac.kr}}

\vskip 0.5cm

{\it $^a\,$ Department of Physics and Photon Science, Gwangju Institute of Science and Technology,  123 Cheomdangwagi-ro, Buk-gu, Gwangju  61005, Korea  } \\

\end{center}

\thispagestyle{empty}

\vskip3cm


\centerline{\bf ABSTRACT} \vskip 4mm

In crystals with low symmetry, the principal axes of response tensors are not fixed by symmetry and can depend on the scale at which they are probed. We study this effect in a holographic model with two periodic deformations that have different wavelengths and point along non-orthogonal directions. The competition between the two deformations makes the principal axes of the spatial metric rotate continuously along the radial direction. For weak deformations, we derive an analytic expression for this rotation and explain it by the change of the relative contributions of the two deformations along the flow. At zero temperature, the geometry approaches anti-de Sitter space at both ends of the flow. We then study how the rotation appears in the boundary entanglement entropy and two-point functions, and find that they keep different information about the intermediate geometry. At finite temperature, the same weak-deformation analysis gives the temperature dependence of the rotation, which, for the parameters studied here, peaks at an intermediate temperature. The principal axes of the boundary stress tensor then generally differ from those of the horizon geometry. Since the DC conductivity of a probe gauge field follows the horizon axes, this difference appears as a temperature-dependent misalignment between the stress tensor and the DC conductivity. We also check the thermodynamic consistency of these solutions.


\end{titlepage}

\renewcommand{\thefootnote}{\arabic{footnote}}
\setcounter{footnote}{0}

\makeatletter
\renewcommand*\l@section[2]{%
  \ifnum\c@tocdepth>\z@
    \addpenalty\@secpenalty
    \setlength\@tempdima{1.5em}%
    \begingroup
      \parindent\z@ \rightskip\@pnumwidth
      \parfillskip-\@pnumwidth
      \leavevmode\bfseries
      \advance\leftskip\@tempdima
      \hskip-\leftskip
      #1\nobreak\hfil\nobreak
      \hb@xt@\@pnumwidth{\hss #2\kern-\p@\kern\p@}\par
    \endgroup
  \fi}
\makeatother

\tableofcontents

\section{Introduction}
\label{sec:Intro}

Gauge/gravity duality gives a useful framework to study strongly coupled systems~\cite{Hartnoll:2009sz,McGreevy:2009xe,Hartnoll:2016apf}. It relates gravity in an asymptotically anti--de Sitter (AdS) space to a quantum field theory on its boundary~\cite{maldacena,Gubser:1998bc,Witten:1998qj}, and a bulk field near the boundary plays the role of the source of the dual operator through $Z_{CFT}[J]=Z_{\rm AdS}[\phi \rightarrow J]$. In this framework, holographic charge transport is computed from fluctuations of the bulk gauge field on a background with a temporal component $A_t$~\cite{Hartnoll:2007ih,Iqbal:2008by,Faulkner:2010zz,Horowitz:2012ky}. At finite density, the conserved momentum leads to an infinite DC conductivity and a $\delta(\omega)$ contribution~\cite{Hartnoll:2012rj,Hartnoll:2016apf}. Momentum relaxation has been studied by perturbative Umklapp scattering and in lattice, massive-gravity and axion models~\cite{Hartnoll:2012rj,Horowitz:2012ky,Vegh:2013sk,Blake:2013bqa,Andrade:2013gsa,Donos:2014uba,Donos:2014cya,Kim:2014bza,Baggioli:2021xuv}, and anisotropic backgrounds have also been constructed~\cite{Mateos:2011ix,Mateos:2011tv,Donos:2012js,Giataganas:2017koz,Khimphun:2016ikw,Khimphun:2017mqb}.

The Q-lattice of Donos and Gauntlett uses a complex scalar field with a spatially periodic phase~\cite{Donos:2013eha,Donos:2014uba}. For the ansatz $\Phi(z,\mathbf{x})=\phi(z)e^{i\mathbf{k} \cdot \mathbf{x}}$, the global $U(1)$ symmetry removes the spatial dependence from the equations for the radial profiles. When the scalar profiles decay in the infrared (IR), the geometry can return to the same AdS vacuum, which gives a boomerang renormalization group (RG) flow~\cite{Chesler:2013qla,Donos:2017ihe,Donos:2017sba,C_ceres_2024}. Two orthogonal Q-lattices have been used to study direction-dependent transport and diffusion~\cite{LiuWu:2022}, and the entanglement entropy and mutual information of strips with arbitrary orientations have been studied in Ref.~\cite{LiuNiuWu:2019}. Holographic entanglement entropy has also been used to probe momentum relaxation and anisotropic vector order~\cite{Kim:2018mgz,Park:2022oek}. In a boomerang flow with a fixed anisotropic direction, the entropic $c$-functions of strips with different orientations approach different IR values~\cite{Hoyos:2020zeg}. A holographic p-wave model also shows a scale-dependent anisotropy and a $90^\circ$ exchange of the preferred direction at an isotropic point~\cite{ChenEtAl:2025}.

In this paper, we study a different effect, a continuous radial rotation of the principal axes induced by non-orthogonal sources, and compare its signatures in entropic and correlation probes. In these earlier works, the preferred directions are fixed by the lattice or by the order parameter, and only the strength of the anisotropy or the ordering of the axes changes with scale. Oblique lattices also appear as spontaneously generated phases, where the thermodynamically preferred lattice has an isotropic average stress~\cite{Donos:2015eew}. Anisotropic thermodynamics and transport have also been studied in axion models with an anisotropy or a shear strain~\cite{Ji:2022strain,BallonBayona:2024axion}, where the conductivity tensor is diagonal in the principal frame of the strain. In the present model, the directions themselves rotate continuously along the RG flow, and at finite temperature this rotation appears as a misalignment between two boundary response tensors, the stress tensor and the DC conductivity. This rotation is also different from that of helical lattices built on the Bianchi VII$_0$ geometry~\cite{Donos:2012js}. In a helical lattice, the anisotropy axes rotate along a spatial direction of the boundary theory, whereas in the present model they rotate along the radial direction, that is, with the energy scale.

The rotation of principal axes is constrained by symmetry. Crystal symmetry constrains response tensors through Neumann's principle, which states that the symmetry elements of any physical property of a crystal must include those of the point group of the crystal~\cite{Nye}. Under orthorhombic or higher symmetry, a symmetric second-rank response tensor can be diagonalized in a fixed crystallographic frame. In a monoclinic crystal, however, symmetry fixes only one axis, and the other axes can vary with temperature~\cite{Kuppers} and frequency~\cite{Schubert:2016}. An oblique lattice is the two-dimensional analogue of this case, and its point group contains only the rotation by $\pi$. In the same way, generic periodic sources with non-orthogonal wavevectors $\mathbf{k}_1$ and $\mathbf{k}_2$ do not constrain the response axes by reflection symmetry. Therefore, the evolution of the axes from the ultraviolet (UV) to the IR is determined by the dynamics of the competing deformations.

To be specific, we consider a Q-lattice with two complex scalars whose wavevectors are non-orthogonal and have different lengths. In this model, the principal axes of the spatial bulk metric rotate along the radial direction relative to the fixed UV boundary frame. We call the total rotation angle between the UV and the IR the twist. At zero temperature and at leading quadratic order in the source amplitudes, the two lattice directions contribute to the UV and IR anisotropies with the weights $\phi_{a1}^2k_a$ and $\phi_{a1}^2/k_a^2$, respectively. The resulting expression predicts the twist without free parameters when the source amplitudes are small compared with the wavenumbers. Reflection symmetry fixes a common pair of nonrotating axes, whereas generic oblique source data allow a continuous rotation. The zero-temperature solutions describe anisotropic boomerang flows, and we study the rotation through three boundary probes, the strip entanglement entropy, an entropic $c$-function and the two-point function of a heavy operator. At finite temperature, the stress tensor obtained by holographic renormalization agrees with the one derived from the free energy. The mechanical pressure and the lattice stress, which is the response of the free energy to a deformation of the lattice, have the same anisotropic part, and its axes coincide with those of the UV metric anisotropy and can differ from the horizon axes.

This paper is organized as follows. In Sec.~\ref{sec:Qlattice}, we introduce the model and the zero-temperature solutions and derive the twist. In Sec.~\ref{sec:RG}, we study the RG flow and the boundary probes. In Sec.~\ref{sec:finitetemp}, we present the finite-temperature solutions, derive the temperature dependence of the twist, and study their thermodynamics and holographic renormalization. App.~\ref{app:pert} gives the black brane at quadratic order in the sources, on which the analysis of the twist is based. We discuss the results and possible extensions in Sec.~\ref{sec:Discussion}.

\section{Q-lattice with two-oscillation modes}
\label{sec:Qlattice}

We consider four-dimensional Einstein gravity coupled to two complex scalar fields without a Maxwell field. This is an extension of the Q-lattice model of Donos and Gauntlett~\cite{Donos:2013eha}, and the action is
\be
S=\frac{1}{16\pi G}\int d^4x\,\sqrt{-g}\,\Big[R+\frac{6}{L^2}-\sum_{a=1}^{2}\Big(\partial_\mu\Phi_a\,\partial^\mu\bar{\Phi}_a+m_a^2\,\Phi_a\bar{\Phi}_a\Big)\Big]
+\frac{1}{8\pi G}\int_{\partial M} d^3x\,\sqrt{-\gamma}\,K ,
\la{eq:action}
\ee
where $\gamma_{\mu\nu}$ and $K$ are the induced metric and the extrinsic curvature at the cutoff $z=z_c$~\cite{Gibbons:1976ue}. We set $m_a^2L^2=-2$. To renormalize the action, we add the counterterm~\cite{deBoer:1999tgo,Kraus:1999di,Kalkkinen:2001vg,Martelli:2002sp,Papadimitriou:2004ap,Papadimitriou:2004rz,Elvang:2016tzz}
\be
S_{\rm ct}=-\frac{1}{16\pi G}\int_{z=z_c} d^3x\,\sqrt{-\gamma}\,\Big[\frac{4}{L}+L\,\mathcal{R}[\gamma]+\frac{1}{L}\sum_{a=1}^{2}\Phi_a\bar{\Phi}_a\Big] .
\la{eq:counterterm}
\ee
On the flat boundary, these counterterms remove all divergences. A finite counterterm would have to be a local $U(1)\times U(1)$-invariant term of dimension three. Polynomials in $\Phi_a\bar\Phi_a$ cannot have this dimension, and $\sqrt{-\gamma}\,\gamma^{ij}\partial_i\Phi_a\partial_j\bar\Phi_a$ vanishes as $z_c\to0$. Therefore, the renormalized free energy and stress tensor below have no finite-counterterm ambiguity. We take the two complex scalars in the form
\be
\Phi_1=\phi_1(z)\, e^{i\mathbf{k}_1\cdot\mathbf{x}} \quad\text{and}\quad \Phi_2=\phi_2(z)\, e^{i\mathbf{k}_2\cdot\mathbf{x}}
\la{eq:complexscalars}
\ee
with the wavevectors
\be
\mathbf{k}_1=(k_1,0) \quad\text{and}\quad \mathbf{k}_2=(k_2\cos\alpha,k_2\sin\alpha) ,
\la{eq:wavenumbers}
\ee
where $\alpha$ is the angle between the two wavevectors. Each scalar has a global phase symmetry~\cite{Donos:2013eha}. The dual scalar operators have the dimensions $\Delta_a=\frac{3}{2}\pm(\frac{9}{4}+m_a^2)^{\frac{1}{2}}$. For $m_1^2L^2=m_2^2L^2=-2$, the two fields satisfy Klein--Gordon equations with the same mass, and both $\Delta_a=1$ and $\Delta_a=2$ are allowed~\cite{Breitenlohner:1982jf,Witten:1998qj,Klebanov:1999tb}. We use the standard quantization with $\Delta_a=2$. The leading coefficients $\phi_{a1}$ are then the boundary sources, which have dimension $3-\Delta_a=1$ and give relevant deformations, and the subleading coefficients $\phi_{a2}$ determine the expectation values of the dual operators. Varying the action gives the Einstein equations
\be
R_{\mu\nu}-\frac{1}{2}R\,g_{\mu\nu}-\frac{3}{L^2}\,g_{\mu\nu}=\frac{1}{2}\,T_{\mu\nu},
\la{eq:Einstein}
\ee
where the stress tensor of the scalar fields is
\be
T_{\mu\nu}=\sum_{a=1}^{2}\Big[\partial_\mu\Phi_a\,\partial_\nu\bar{\Phi}_a+\partial_\nu\Phi_a\,\partial_\mu\bar{\Phi}_a-g_{\mu\nu}\Big(\partial_\rho\Phi_a\,\partial^\rho\bar{\Phi}_a+m_a^2\,\Phi_a\bar{\Phi}_a\Big)\Big],
\la{eq:Tmunu}
\ee
and the equations of the two complex scalars
\be
\frac{1}{\sqrt{-g}}\,\partial_\mu\Big(\sqrt{-g}\,g^{\mu\nu}\,\partial_\nu\Phi_a\Big)-m_a^2\,\Phi_a=0 \quad\text{for}\quad a=1,2 .
\la{eq:KG}
\ee

\subsection{Zero-temperature solutions}
\label{sec:zerotemp}

To study the principal axes of the spatial metric and of the boundary response tensors, we take the metric ansatz
\be
ds^2=\frac{L^2}{z^2}(-a(z)dt^2+dz^2+h_{ij}(z)dx^idx^j)
\la{eq:metric ansatz}
\ee
with $L=1$. The scalar sources and the wavevectors are fixed boundary data. The asymptotically AdS$_4$ solution with $a(0)=1$ and $h_{ij}(0)=\delta_{ij}$ has the UV expansion~\cite{Fefferman:1985,Fefferman:2007rka,deHaro:2000vlm}
\be
a(z)&=1-\frac{\phi_{11}^2+\phi_{21}^2}{4}\,z^2+a_3\,z^3+a_4\,z^4+O(z^5),\\
h_{ij}(z)&=\Big(1-\frac{\phi_{11}^2+\phi_{21}^2}{4}\,z^2\Big)\delta_{ij}+h^{(3)}_{ij}\,z^3+h^{(4)}_{ij}\,z^4+O(z^5),\\
\phi_a(z)&=\phi_{a1}\,z+\phi_{a2}\,z^2+\frac{\phi_{a1}}{8}\Big(4k_a^2+3(\phi_{11}^2+\phi_{21}^2)\Big)z^3\\
&\quad+\frac{1}{12}\Big[\phi_{a2}\Big(2k_a^2+3(\phi_{11}^2+\phi_{21}^2)\Big)-3\phi_{a1}\Big(a_3+h^{(3)}_{xx}+h^{(3)}_{yy}\Big)\Big]z^4+O(z^5),
\la{eq:UVexp}
\ee
with
\be
a_4&=-\frac{1}{64}\Big[7\big(\phi_{11}^2+\phi_{21}^2\big)^2+16\big(\phi_{12}^2+\phi_{22}^2\big)\Big],\\
h^{(4)}_{xx}&=a_4-\frac{1}{2}\Big(k_1^2\phi_{11}^2+k_2^2\phi_{21}^2\cos^2\alpha\Big)
\quad\text{and}\quad
h^{(4)}_{yy}=a_4-\frac{1}{2}\,k_2^2\phi_{21}^2\sin^2\alpha,\\
h^{(4)}_{xy}&=-\frac{1}{4}\,k_2^2\phi_{21}^2\sin2\alpha .
\la{eq:UVcoef}
\ee
These coefficients can be written in the compact form $h^{(4)}_{ij}=a_4\delta_{ij}-\frac{1}{2}\sum_a\phi_{a1}^2\,k_{a,i}k_{a,j}$. The $z^3$ coefficients satisfy the constraint
\be
3\Big(a_3+h^{(3)}_{xx}+h^{(3)}_{yy}\Big)+4\Big(\phi_{11}\phi_{12}+\phi_{21}\phi_{22}\Big)=0 .
\la{eq:UVconstraint}
\ee
At fixed sources, the four metric coefficients at $O(z^3)$ and the two scalar coefficients $\phi_{a2}$ obey this one constraint, which leaves five free parameters. The metric is isotropic up to $O(z^2)$. Its leading anisotropy $h^{(3)}_{ij}$ determines the UV principal axes and enters the renormalized stress tensor~\cite{deHaro:2000vlm,Skenderis:2002wp}, as we discuss in Sec.~\ref{sec:twist}.

We construct the branch on which the scalars vanish in the IR and the geometry returns to AdS$_4$ with the UV radius, as in the boomerang Q-lattice flows~\cite{Chesler:2013qla,Donos:2017ihe}. At zeroth order, the IR metric is
\be
ds^2=\frac{L^2}{z^2}(-a^{(0)}(z)dt^2+dz^2+h^{(0)}_{ij}(z)dx^idx^j)
\la{eq:IR zeroth}
\ee
with $a^{(0)}=a_\infty$ and $h^{(0)}_{ij}(z)=h_{\infty,ij}$. Solving the Klein--Gordon equations on the background \Eqref{eq:IR zeroth}, we obtain the exact scalar solutions
\be
\phi_a''-\frac{2}{z}\,\phi_a'+\Big(\frac{2}{z^2}-p_a^2\Big)\phi_a=0
\quad\Longrightarrow\quad
\phi_a^{(1)}(z)=C_a\,z\,e^{p_a z}+\epsilon_a\,z\,e^{-p_a z}
\la{eq:IRscalar}
\ee
with
\be
p_a=\sqrt{k_a\cdot h_\infty^{-1}\cdot k_a}=\sqrt{h_\infty^{ij}\,k_{a,i}k_{a,j}} .
\la{eq:pa}
\ee
IR regularity requires $C_a=0$. The remaining modes decay exponentially and define the linear scalar perturbations with the amplitudes $\epsilon_a$. Substituting them into \Eqref{eq:Tmunu}, we obtain the stress tensor at quadratic order in the amplitudes,
\be
T_{tt}&=a_\infty\sum_{a}\epsilon_a^2\,e^{-2p_a z}\Big(2p_a^2z^2-2p_az-1\Big)
\quad\text{and}\quad
T_{zz}=\sum_{a}\epsilon_a^2\,e^{-2p_a z}\Big(3-2p_az\Big),\\
T_{ij}&=\sum_{a}\epsilon_a^2\,e^{-2p_a z}\Big[2z^2\,k_{a,i}k_{a,j}-\Big(2p_a^2z^2-2p_az-1\Big)h_{\infty,ij}\Big]
\quad\text{and}\quad
T_{tz}=T_{ti}=T_{zi}=0 .
\la{eq:IRTmunu}
\ee
This stress tensor determines the metric correction, and the metric correction in turn determines the cubic scalar correction. As a result, we find
\be
a(z)&=a_\infty\Big[1+\sum_{b}\epsilon_b^2\,F(z,p_b)\Big]+O(\epsilon^4),\\
h_{ij}(z)&=h_{\infty,ij}+\sum_{b}\epsilon_b^2\Big[F(z,p_b)\,h_{\infty,ij}-G(z,p_b)\,k_{b,i}k_{b,j}\Big]+O(\epsilon^4),\\
\phi_a(z)&=\epsilon_a\,z\,e^{-p_a z}+\sum_{b}\epsilon_a\epsilon_b^2\,z\,e^{-(p_a+2p_b)z}\,P_{ab}(z)+O(\epsilon^5),
\la{eq:IRexp}
\ee
where
\be
F(z,p)=\frac{2pz+1}{8p^2}\,e^{-2pz}
\quad\text{and}\quad
G(z,p)=\frac{2p^2z^2+2pz+1}{4p^4}\,e^{-2pz} .
\la{eq:FG}
\ee
These functions satisfy $F''-\frac{2}{z}F'=\big(pz+\frac{1}{2}\big)e^{-2pz}$ and $G''-\frac{2}{z}G'=2z^2e^{-2pz}$. The cubic scalar correction is the polynomial
\be
P_{ab}(z)=t_0+t_1z+t_2z^2
\la{eq:Pab}
\ee
with
\be
t_2&=\frac{p_ap_b^3+d_{ab}^2}{8p_b^3\,(p_a+p_b)},\\
t_1&=\frac{2d_{ab}^2\,(2p_a+3p_b)-p_b^2\big(p_a^3+2p_a^2p_b+p_ap_b^2+2p_b^3\big)}{16p_b^4\,(p_a+p_b)^2},\\
t_0&=\frac{d_{ab}^2\big(3p_a^2+8p_ap_b+6p_b^2\big)+p_b^2\big(p_b^4+3p_ap_b^3-p_a^2p_b^2-3p_a^3p_b-p_a^4\big)}{16p_b^5\,(p_a+p_b)^3},
\la{eq:Pcoef}
\ee
where $d_{ab}=k_a\cdot h_\infty^{-1}\cdot k_b$. We solve the coupled equations order by order, with the metric corrections at even orders and the scalar corrections at odd orders. The residuals of all six equations vanish up to the retained order. The expansion contains four metric constants and two scalar amplitudes. After we fix the time normalization by $a(0)=1$, five parameters remain, which matches the counting of the UV expansion.

\begin{figure}[t]
\centering
\begin{subfigure}[b]{0.48\textwidth}
\centering
\includegraphics[width=\textwidth]{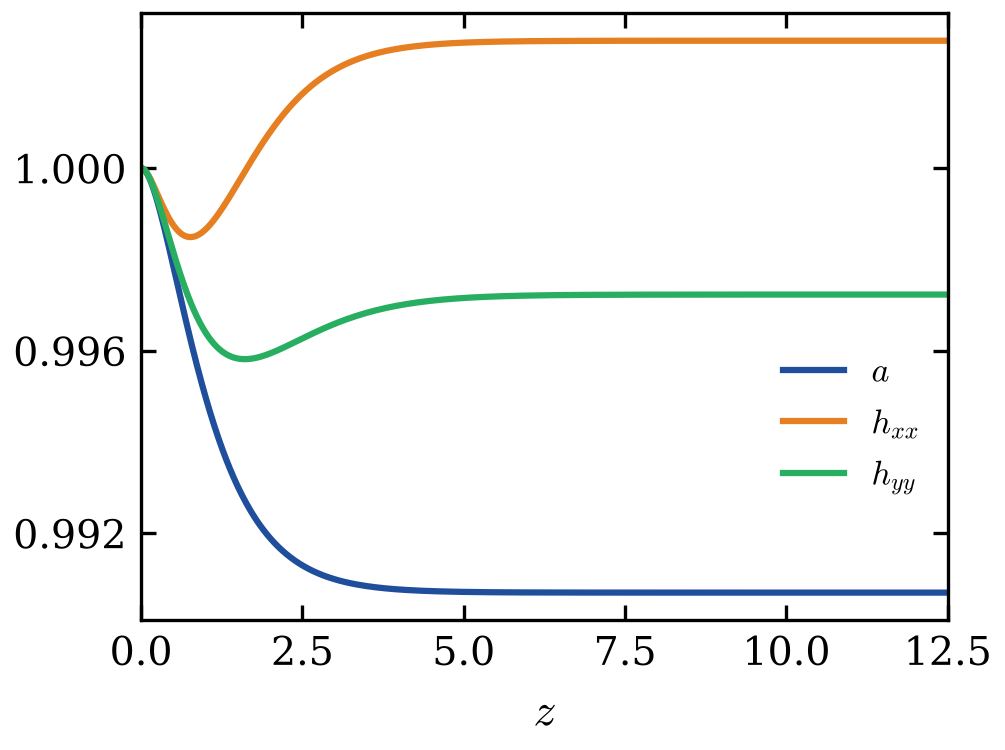}
\caption{$a$, $h_{xx}$ and $h_{yy}$}
\label{fig:T0metric_a}
\end{subfigure}
\hfill
\begin{subfigure}[b]{0.48\textwidth}
\centering
\includegraphics[width=\textwidth]{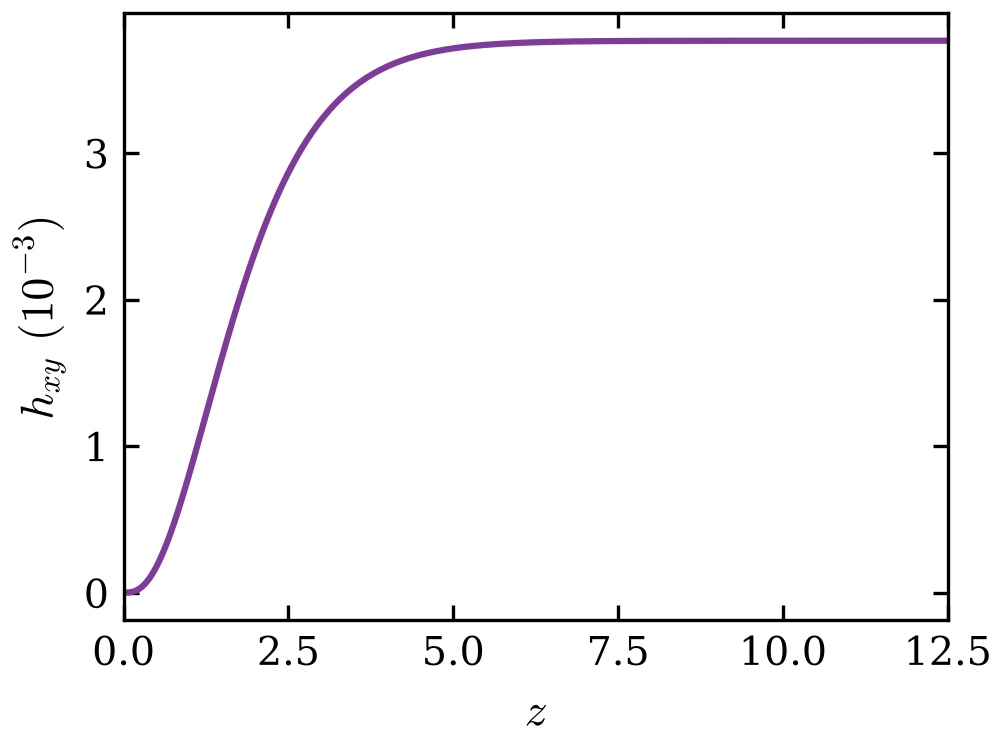}
\caption{$h_{xy}$}
\label{fig:T0metric_b}
\end{subfigure}
\caption{Zero-temperature metric for $(\phi_{11},\phi_{21})=(0.20,0.15)$, $k_1=1$, $k_2=0.8$ and $\alpha=\pi/3$. (a) Diagonal components $a(z)$, $h_{xx}(z)$ and $h_{yy}(z)$. (b) Off-diagonal component $h_{xy}(z)$.}
\label{fig:T0metric}
\end{figure}

\begin{figure}[t]
\centering
\begin{subfigure}[b]{0.48\textwidth}
\centering
\includegraphics[width=\textwidth]{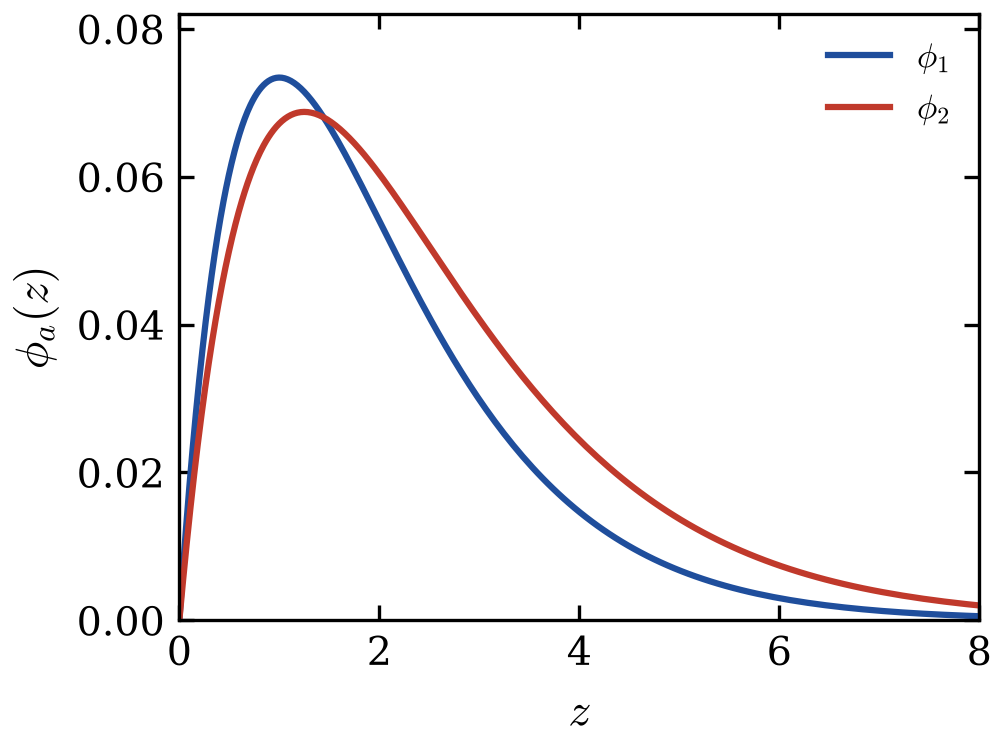}
\caption{$\phi_a(z)$}
\label{fig:T0scalar_a}
\end{subfigure}
\hfill
\begin{subfigure}[b]{0.48\textwidth}
\centering
\includegraphics[width=\textwidth]{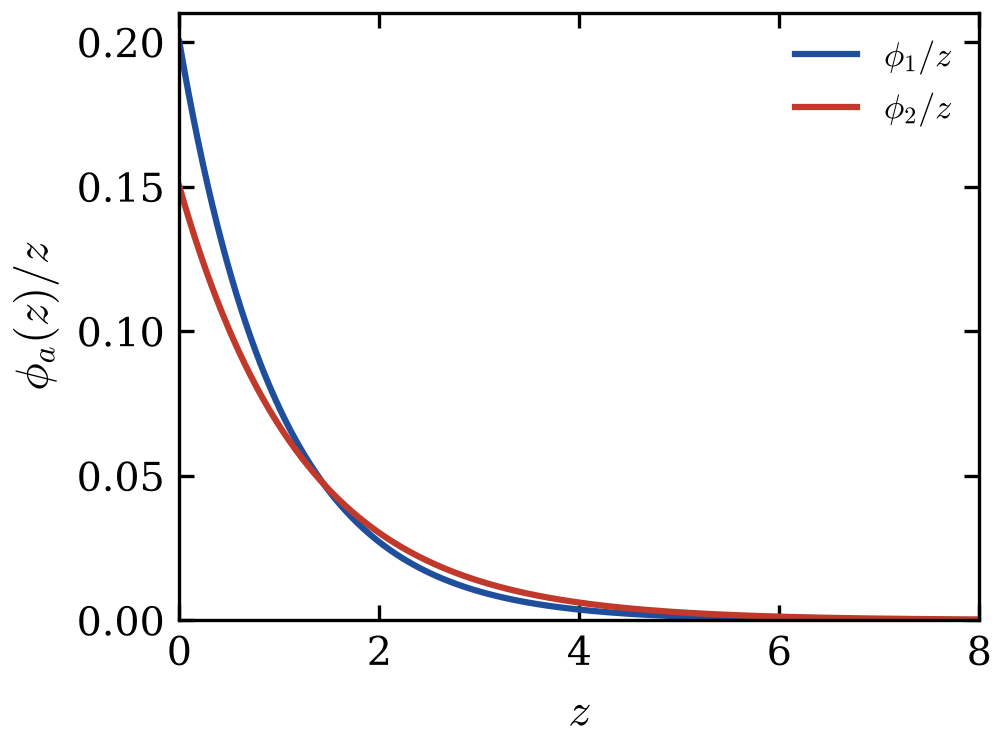}
\caption{$\phi_a(z)/z$}
\label{fig:T0scalar_b}
\end{subfigure}
\caption{Scalar profiles of the solution in \Figref{fig:T0metric}. (a) $\phi_a(z)$. (b) $\phi_a(z)/z$, whose UV limits reproduce the sources $0.20$ and $0.15$. The IR profiles decay as $z\,e^{-p_az}$. Because of the back-reaction, the IR amplitudes differ from the UV sources.}
\label{fig:T0scalar}
\end{figure}

We obtain the full solutions numerically by the shooting method~\cite{Dias:2015nua} with $16\pi G=1$ and $L=1$, and Figs.~\ref{fig:T0metric} and \ref{fig:T0scalar} show a representative solution. The scalars vanish as $z e^{-p_a z}$ in the IR, and the metric returns to AdS$_4$ with a constant spatial matrix. We measure the radial rotation in the fixed UV Cartesian frame, in which the $x$-axis lies along $\boldsymbol{k}_1$, by using $\tan(2\theta)=2h_{xy}/(h_{xx}-h_{yy})$. A constant rotation of the frame shifts all angles by the same amount and does not change their radial differences. For this solution, the angle $\theta_{\rm metric}(z)$ increases monotonically from the UV value $13.32^\circ$, fixed by $h^{(3)}_{ij}$, to the IR value $26.77^\circ$, fixed by $h_{\infty,ij}$. Therefore, the twist $\Delta\theta=\theta_{IR}-\theta_{UV}$ of this solution is $\Delta\theta\simeq13.45^\circ$.

The equations are invariant under the scaling $z\to\lambda z$ and $x^\mu\to\lambda x^\mu$. Under this scaling, the sources, wavenumbers and temperature transform as $(\phi_{a1},k_a,T)\to(\phi_{a1},k_a,T)/\lambda$, while $\phi_{a2}\to\phi_{a2}/\lambda^2$ and $a_3,h^{(3)}_{ij}\to\lambda^{-3}(a_3,h^{(3)}_{ij})$. Therefore, the source dimension $3-\Delta=1$ is the same as those of $k_a$ and $T$. If we set $k_1=1$, the remaining parameters are the ratios $\phi_{11}/k_1$, $\phi_{21}/k_1$ and $k_2/k_1$, the angle $\alpha$ and $T/k_1$. As a result, there are four parameters at zero temperature and five at finite temperature. At $T=0$, the three components of $h_{\infty,ij}$ and the two amplitudes $\epsilon_a$ are fixed by $h_{ij}(0)=\delta_{ij}$ and the prescribed $\phi_{a1}$, and a rescaling of $t$ sets $a(0)=1$.

We now discuss the uniqueness and stability of this branch. The four second-order Einstein equations for $a$ and $h_{ij}$, the radial constraint and the two scalar equations require eleven integration constants. At fixed boundary metric and scalar sources, five of them remain free in the UV. In the IR, regularity leaves the six constants $a_\infty$, $h_{\infty,ij}$ and $\epsilon_a$, and the time normalization removes $a_\infty$. The remaining five IR parameters match the five UV conditions $h_{ij}(0)=\delta_{ij}$ and the prescribed $\phi_{a1}$, so the regular solutions are generically isolated. In the small-source expansion, the branch connected to AdS$_4$ is unique at each order, because regularity selects the decaying scalar mode and the IR excludes the homogeneous $z^3$ metric mode. Our scans in Sec.~\ref{sec:twist} show no fold or bifurcation, but we have not excluded other branches with a different IR. Since $m_a^2L^2=-2$ lies above the Breitenlohner--Freedman bound $-9/4$~\cite{Breitenlohner:1982jf} and the IR is the same AdS$_4$, the scalars do not condense at either end of the flow. The black branes in Sec.~\ref{sec:finitetemp} have $C_v=T\,ds/dT>0$ and approach this branch as $T\to0$. We have not studied the quasinormal modes, so the linear dynamical stability of the black branes remains open.
\subsection{Origin of the twist}
\label{sec:twist}

\begin{figure}[t]
\centering
\begin{subfigure}[b]{0.48\textwidth}
\centering
\includegraphics[width=\textwidth]{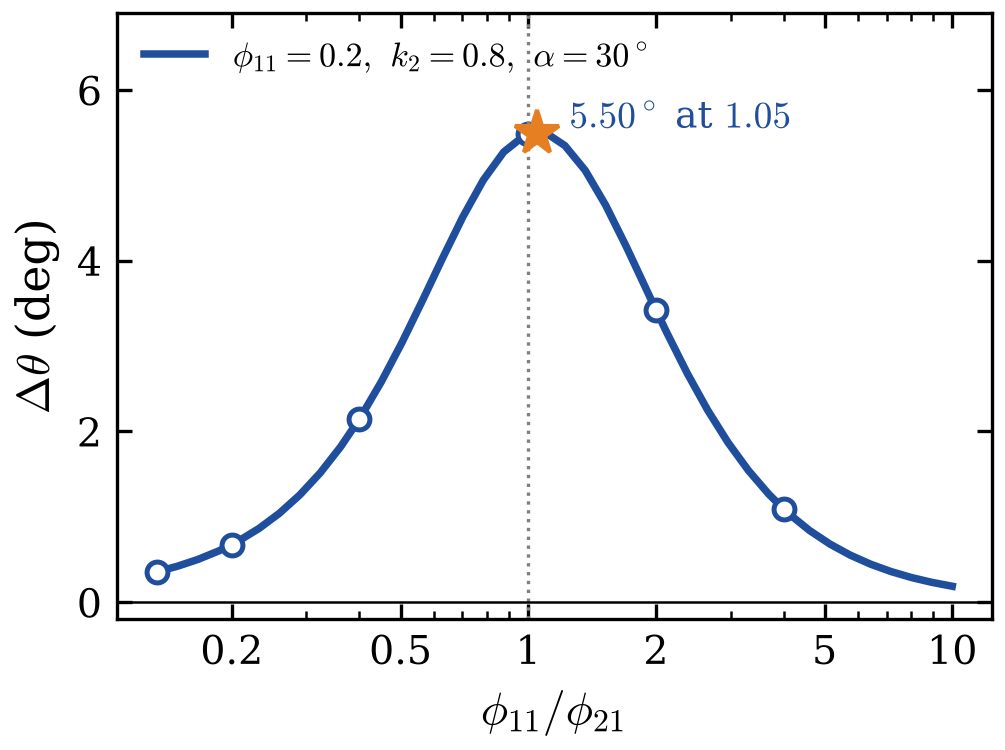}
\caption{source ratio $\phi_{11}/\phi_{21}$}
\label{fig:twist_source_k_a}
\end{subfigure}
\hfill
\begin{subfigure}[b]{0.48\textwidth}
\centering
\includegraphics[width=\textwidth]{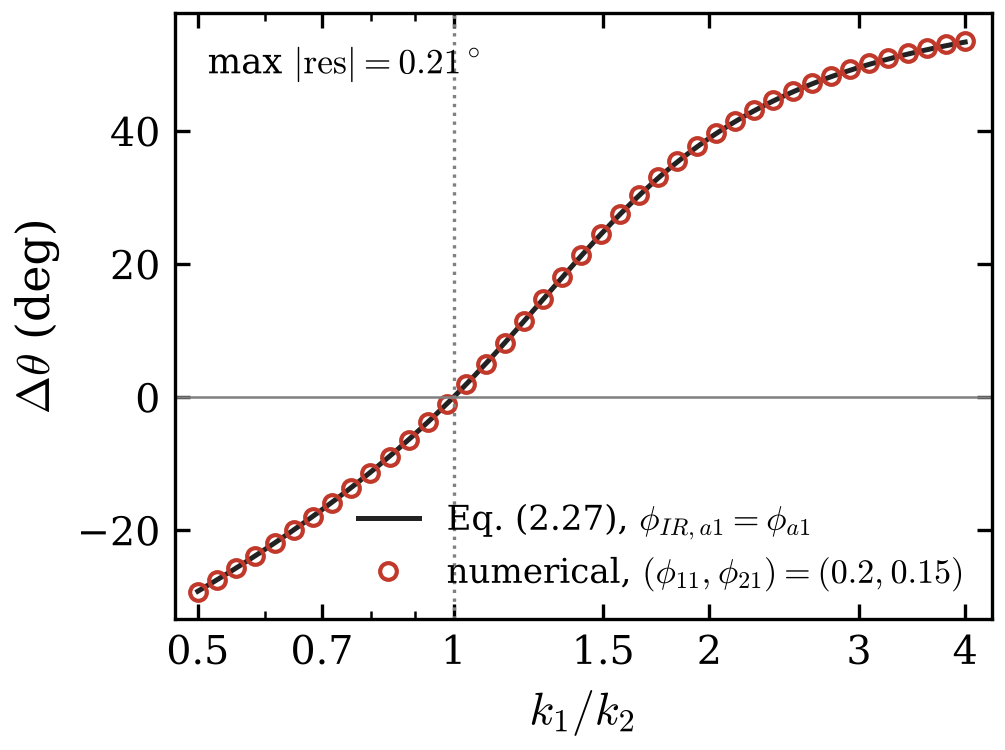}
\caption{wavenumber ratio $k_1/k_2$}
\label{fig:twist_source_k_b}
\end{subfigure}
\caption{Zero-temperature twist $\Delta\theta=\theta_{IR}-\theta_{UV}$ with $k_1=1$. (a) Scan of the source ratio at $\phi_{11}=0.2$, $k_2=0.8$ and $\alpha=30^\circ$. The star marks the maximum of $|\Delta\theta|$. (b) Scan of the wavenumber ratio at $(\phi_{11},\phi_{21})=(0.2,0.15)$ and $\alpha=60^\circ$, compared with the parameter-free prediction \Eqref{eq:dtheta} with $\phi_{IR,a1}=\phi_{a1}$.}
\label{fig:twist_source_k}
\end{figure}

\begin{figure}[t]
\centering
\begin{subfigure}[b]{0.48\textwidth}
\centering
\includegraphics[width=\textwidth]{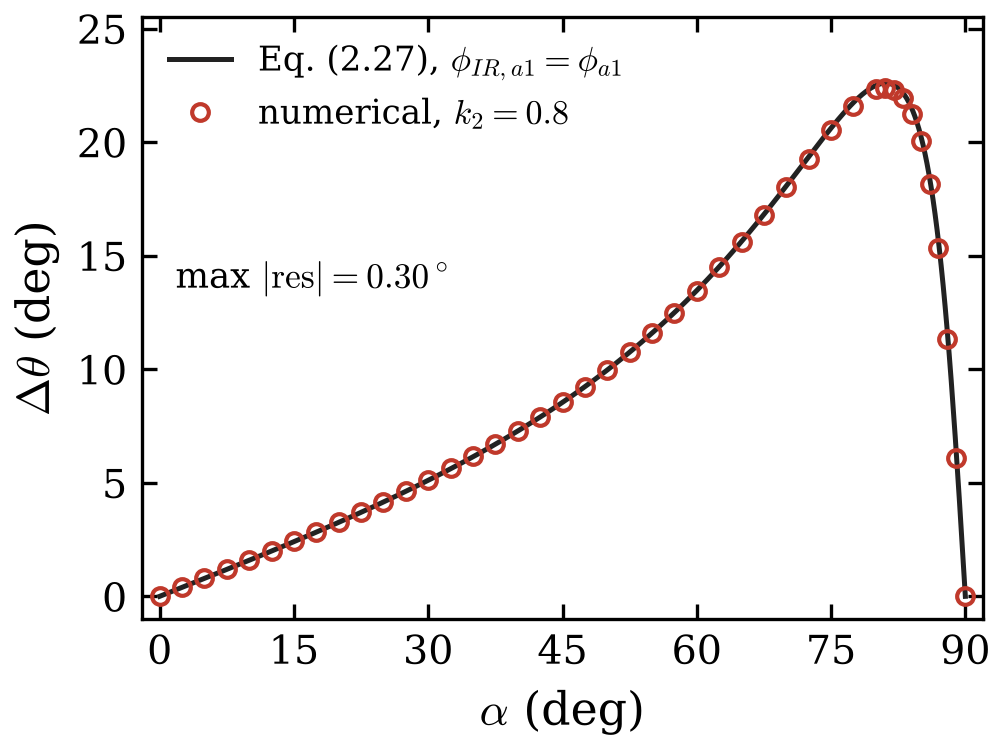}
\caption{$(\phi_{11},\phi_{21})=(0.2,0.15)$}
\label{fig:twist_alpha_small}
\end{subfigure}
\hfill
\begin{subfigure}[b]{0.48\textwidth}
\centering
\includegraphics[width=\textwidth]{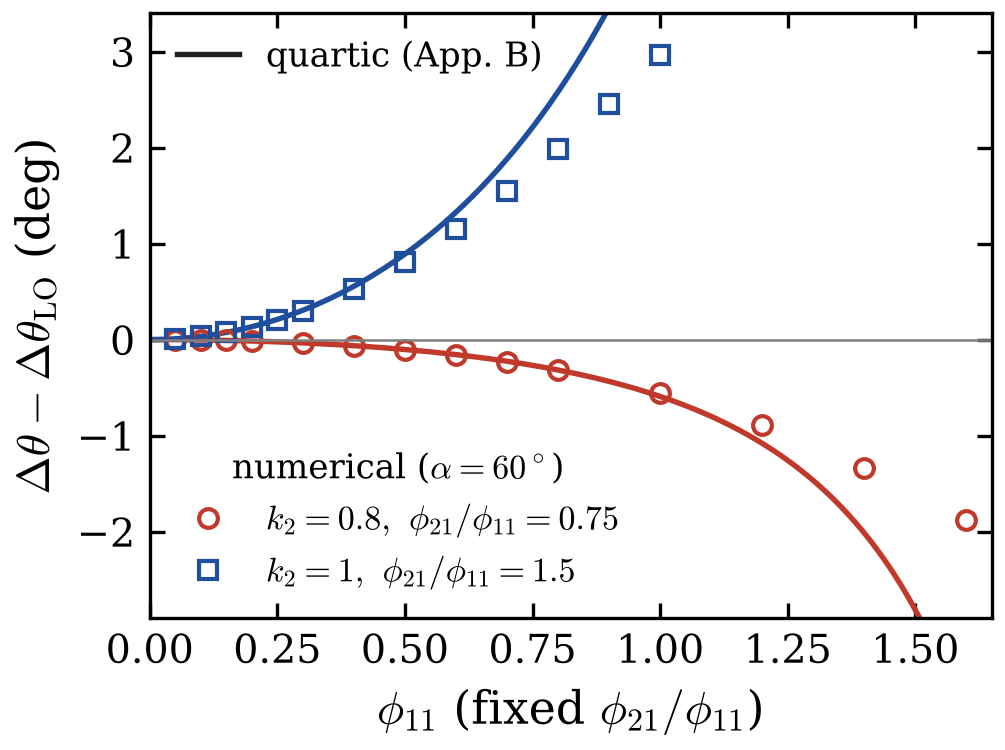}
\caption{nonlinear correction at fixed source ratio}
\label{fig:twist_alpha_large}
\end{subfigure}
\caption{Zero-temperature twist $\Delta\theta=\theta_{IR}-\theta_{UV}$ with $k_1=1$. (a) Angular dependence for $(\phi_{11},\phi_{21})=(0.2,0.15)$ and $k_2=0.8$, with the parameter-free prediction \Eqref{eq:dtheta} with $\phi_{IR,a1}=\phi_{a1}$. (b) Deviation from the leading-order twist \Eqref{eq:dtheta} at $\alpha=60^\circ$, as the sources grow at a fixed ratio. Symbols are the numerical solutions, for $k_2=0.8$ with $\phi_{21}/\phi_{11}=0.75$ and for $k_2=1$ with $\phi_{21}/\phi_{11}=1.5$. Solid curves use the quartic-order weights of App.~\ref{app:quartic} in \Eqref{eq:tan2theta4}, with no fitted parameter.}
\label{fig:twist_alpha_tan}
\end{figure}

We now vary the source amplitudes, the wavenumbers and the lattice angle. The twist $\Delta\theta=\theta_{IR}-\theta_{UV}$ is largest when the two sources compete at unequal wavenumbers, and its dependence on $\alpha$ also depends on their relative strengths. To understand this behavior, we take $\phi_{a1}/k_a\ll1$ and expand to quadratic order under a common rescaling of the sources at fixed wavenumbers. We denote the exact IR amplitudes in \Eqref{eq:IRexp} by $\phi_{IR,a1}\equiv\epsilon_a$. At zeroth order, the background has $a=1$ and $h_{ij}=\delta_{ij}$ everywhere, and the scalar equation on it is
\be
\phi_a''-\frac{2}{z}\phi_a'+\Big(\frac{2}{z^2}-k_a^2\Big)\phi_a=0 .
\la{eq:KGAdS}
\ee
Its solutions are $z\,e^{\pm k_az}$. Regularity selects the decaying mode, and at linear order its UV and IR amplitudes are the same. We keep separate labels for them because the back-reaction at higher order makes them differ,
\be
\phi_{UV,a}(z)=\phi_{a1}\,z\,e^{-k_az}=\phi_{a1}z-k_a\phi_{a1}z^2+O(z^3) \quad\text{and}\quad \phi_{IR,a}(z)=\phi_{IR,a1}\,z\,e^{-k_az} .
\la{eq:phiAdS}
\ee
At quadratic order, we can set $\phi_{IR,a1}=\phi_{a1}$ in the metric. The linear equations for the metric follow from the IR expansion with $h_\infty\to\delta$ and $p_a\to k_a$, and their solutions are given by the same $F$ and $G$ in \Eqref{eq:FG}. At finite source strength, the IR decay rate is instead $p_a$ in \Eqref{eq:pa}. Imposing $h_{ij}(0)=\delta_{ij}$ and removing the IR-growing homogeneous mode $\propto z^3$, we obtain
\be
h_{ij}(z)-\delta_{ij}\simeq\sum_a\phi_{IR,a1}^2\Big[\big(F(z,k_a)-F(0,k_a)\big)\delta_{ij}-\big(G(z,k_a)-G(0,k_a)\big)k_{a,i}k_{a,j}\Big].
\la{eq:hsmall}
\ee
The $F$ terms are isotropic and do not affect the principal axes. Since $G(z,k)\to0$ in the IR, we have
\be
G(0,k)=\frac{1}{4k^4} \quad\text{and}\quad [G(z,k_a)-G(0,k_a)]\,k_{a,i}k_{a,j} \simeq -\frac{1}{4k_a^4}\,k_{a,i}k_{a,j} \quad\text{for}\quad z\to\infty .
\la{eq:Gexp}
\ee
Near the boundary, $G(z,k)-G(0,k)=-\frac{z^3}{3k}+\frac{z^4}{2}+O(z^5)$. Therefore, the anisotropic parts of $h_{ij}$ near the boundary and deep in the IR are
\be
h^{(3)}_{ij}\supset\frac{1}{3}\sum_a\phi_{a1}^2\,k_a\,\hat k_{a,i}\hat k_{a,j},\quad
h^{(4)}_{ij}\supset-\frac{1}{2}\sum_a\phi_{a1}^2\,k_a^2\,\hat k_{a,i}\hat k_{a,j},\quad\text{and}\quad
h_{\infty,ij}\supset\sum_a\frac{\phi_{IR,a1}^2}{4k_a^2}\,\hat k_{a,i}\hat k_{a,j},
\la{eq:hweights}
\ee
where $\hat k_a=\mathbf{k}_a/k_a$. The $z^4$ term reproduces the exact UV coefficient in \Eqref{eq:UVcoef}. For a general tensor $M_{ij}=c\,\delta_{ij}+W_1\hat k_{1,i}\hat k_{1,j}+W_2\hat k_{2,i}\hat k_{2,j}$, the angle of the principal axis is
\be
\tan(2\theta)=\frac{2M_{xy}}{M_{xx}-M_{yy}}=\frac{\sin2\alpha}{\cos2\alpha+\Theta} \quad\text{with}\quad \Theta=\frac{W_1}{W_2} .
\la{eq:tan2theta}
\ee
We call $W_a$ the weight of the $a$-th lattice. Only the ratio $\Theta$ enters, so a factor common to both weights drops out, and below we specify each case only by its weights. From \Eqref{eq:hweights}, the UV and IR weights are
\be
W^{UV}_a=\phi_{a1}^2\,k_a \quad\text{and}\quad W^{IR}_a=\frac{\phi_{IR,a1}^2}{k_a^2} ,
\la{eq:weights}
\ee
and we write $\Theta_{UV}=W^{UV}_1/W^{UV}_2$ and $\Theta_{IR}=W^{IR}_1/W^{IR}_2$. If we identify the UV and IR amplitudes, we find $\Theta_{UV}/\Theta_{IR}=(k_1/k_2)^3$. This implies that unequal wavenumbers allow a rotation in an oblique lattice, and that the twist vanishes at $k_1=k_2$ at leading order. Together with the mirror symmetries discussed below, this explains the zeros in \Figref{fig:twist_source_k} and \Figref{fig:twist_alpha_tan}. The twist is then given by
\be
\Delta\theta=\frac{1}{2}\big[\operatorname{atan2}(\sin2\alpha,\cos2\alpha+\Theta_{IR})-\operatorname{atan2}(\sin2\alpha,\cos2\alpha+\Theta_{UV})\big],
\la{eq:dtheta}
\ee
where the function $\operatorname{atan2}(y,x)$ fixes the quadrant. Away from eigenvalue degeneracies, we follow each principal axis continuously modulo $\pi$. The relative eigenvalue splitting is $\mathcal A_h=\sqrt{(h_{xx}-h_{yy})^2+4h_{xy}^2}/(h_{xx}+h_{yy})$, and the direction is undefined at $\mathcal A_h=0$. Since the angle depends only on the ratio of the weights and not on their overall size, a large rotation angle can appear together with a weak anisotropy.

By Neumann's principle, reflection symmetry fixes a common pair of axes in two cases. The first case is $\alpha=0$ or $\pi/2$. The second case is $k_1=k_2$ with $\phi_{11}=\phi_{21}$, where the reflection about the bisector exchanges the two lattices. A $90^\circ$ exchange of the major and minor axes at a degeneracy does not rotate this fixed frame. For an oblique lattice with equal wavenumbers and unequal amplitudes, there is no such symmetry. However, \Eqref{eq:weights} gives $\Theta_{UV}=\Theta_{IR}$ in this case at leading order, and the nonlinear corrections leave only a small residual twist, $\Delta\theta=0.06^\circ$ for $(\phi_{11},\phi_{21})=(0.2,1.5)$, $k_1=k_2=1$ and $\alpha=30^\circ$. In the same leading-order approximation, the map $\phi_{11}^2/\phi_{21}^2\to(k_1/k_2)\,\phi_{21}^2/\phi_{11}^2$ exchanges the lattice weights between the UV and IR and leaves \Eqref{eq:dtheta} invariant. The fixed point of this map, $\phi_{11}/\phi_{21}=(k_1/k_2)^{1/4}$ where $\Theta_{UV}\Theta_{IR}=1$, is therefore a stationary point of $\Delta\theta$, and numerically it is the maximum of $|\Delta\theta|$. For the parameters of \Figsubref{fig:twist_source_k}{a}, this gives $1.06$, while the numerical maximum is at $1.05$.

For larger sources, the weights receive nonlinear corrections. These start at fourth order in the sources, and we compute them analytically by extending the expansion around pure AdS$_4$ to this order. App.~\ref{app:quartic} gives the result, which includes a new weight along the bisector of the two wavevectors. At leading order, the twist depends only on the source ratio and not on the overall size of the sources. Therefore, we test the nonlinear corrections at a fixed source ratio while we increase the sources. \Figsubref{fig:twist_alpha_tan}{b} shows the deviation $\Delta\theta-\Delta\theta_{\rm LO}$ from the leading-order twist \Eqref{eq:dtheta}. For small sources, it grows quadratically in the overall source amplitude, as expected for a quartic correction to the weights, and the quartic-order weights reproduce it. For $k_2=0.8$, they describe the deviation within $6\%$ up to $\phi_{11}=1$. For $k_1=k_2$, the leading-order twist vanishes, and the whole twist comes from the quartic terms. The quartic-order weights describe it within $10\%$ up to $(\phi_{11},\phi_{21})=(0.5,0.75)$. For larger sources, higher orders become important.

\section{Anisotropic RG flow and the boundary twist}
\label{sec:RG}
\subsection{Boomerang RG flow}

\begin{figure}[t]
\centering
\begin{subfigure}[b]{0.48\textwidth}
\centering
\includegraphics[width=\textwidth]{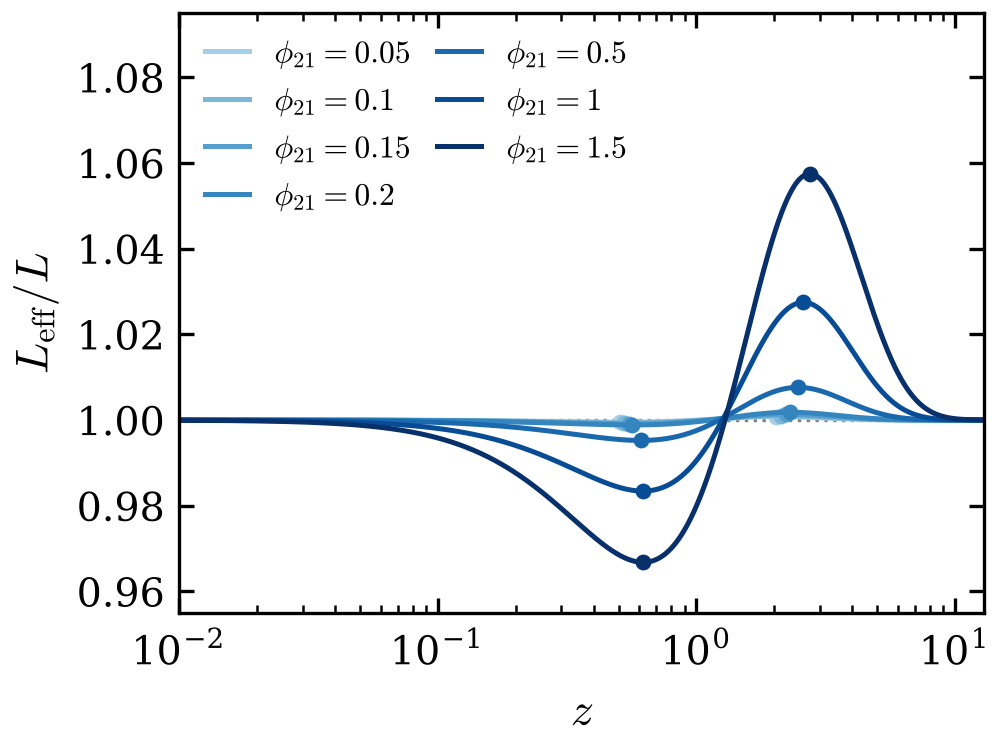}
\caption{different sources $\phi_{21}$}
\label{fig:Leff_a}
\end{subfigure}
\hfill
\begin{subfigure}[b]{0.48\textwidth}
\centering
\includegraphics[width=\textwidth]{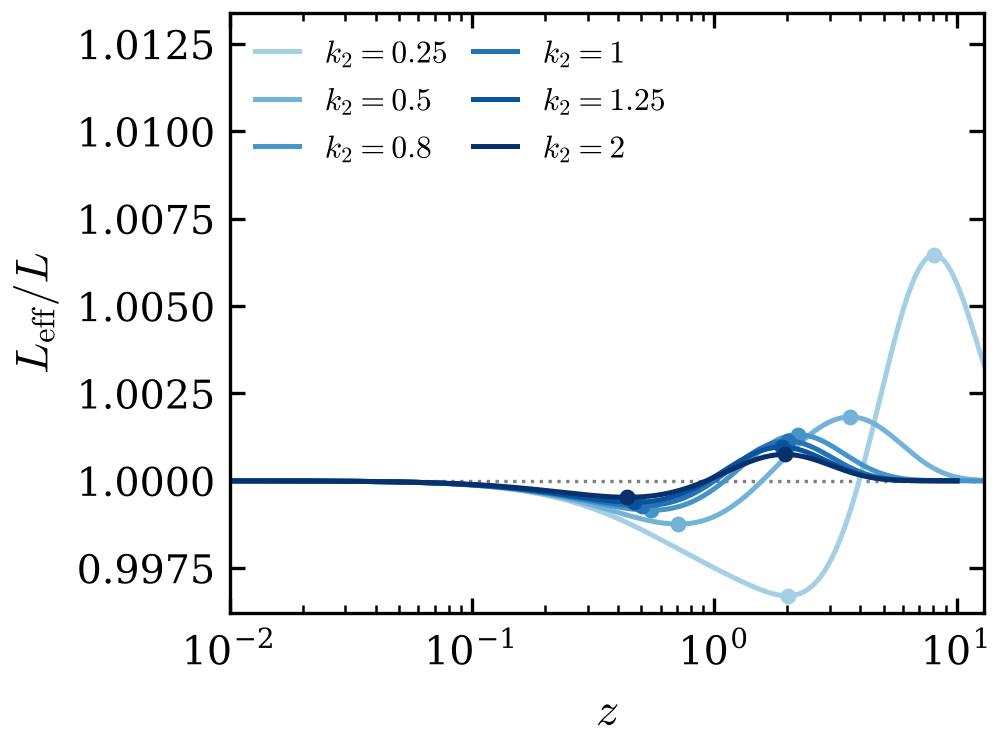}
\caption{different wavenumbers $k_2$}
\label{fig:Leff_b}
\end{subfigure}
\caption{$L_{\rm eff}/L$ for $\phi_{11}=0.2$, $k_1=1$ and $\alpha=60^\circ$. (a) $k_2=0.8$ and $\phi_{21}=0.05$, $0.1$, $0.15$, $0.2$, $0.5$, $1$ and $1.5$. (b) $\phi_{21}=0.15$ and $k_2=0.25$, $0.5$, $0.8$, $1$, $1.25$ and $2$. Dots mark the minimum and the maximum.}
\label{fig:Leff}
\end{figure}

We describe the scalar profiles by the holographic beta functions~\cite{deBoer:1999tgo,Freedman:1999gp,Heemskerk:2010hk,Park:2026kbs}
\be
\beta_a&\equiv\frac{d\phi_a}{dA}=\frac{\phi_a'(z)}{A'(z)} \quad\text{for}\quad a=1,2,\\
A(z)&=\ln\frac{L}{z}+\frac{1}{4}\ln\big(\mathrm{det}\,h(z)\big) \quad\text{with}\quad
A'(z)=-\frac{1}{z}+\frac{1}{4}\,\mathrm{tr}\big(h^{-1}h'\big),
\la{eq:beta}
\ee
where $A(z)$ is the warp factor. When $a\neq h$, the warp factor is not unique, and one could instead use, for example, $\frac{1}{6}\ln(a\,\mathrm{det}\,h)$ built from the full boundary volume element. We use the spatial definition in \Eqref{eq:beta} because the entanglement entropy of a strip, which we use as a probe below, depends on the background only through $\mathrm{det}\,h$ and $h_{ss}$. The beta functions change sign at the turning points of the scalar profiles and vanish in the IR. The trajectory in the $(\phi_1,\phi_2)$ plane returns to the UV origin, which is consistent with a boomerang flow~\cite{Donos:2017ihe,Donos:2017sba,C_ceres_2024}. The corresponding effective radius is defined by
\be
d\Sigma=\frac{L}{z}\,dz \quad\text{and}\quad \eta=-\ln z ,
\la{eq:warp}
\ee
\be
L_{\rm eff}(z)=\Big|\frac{d\Sigma}{dA}\Big|=\frac{L}{|A'(\eta)|} \quad\text{with}\quad
A'(\eta)\equiv\frac{dA}{d\eta}=1+\frac{1}{4}\,\mathrm{tr}\big(h^{-1}\partial_\eta h\big).
\la{eq:Leff}
\ee
As shown in \Figref{fig:Leff}, $L_{\rm eff}$ first decreases, then rises above $1$, and returns to $1$ in the IR. This nonmonotonic behavior is compatible with the broken Lorentz symmetry~\cite{Freedman:1999gp,Chu:2019uoh,C_ceres_2024}. The deviation from $1$ grows with the source amplitude and decreases as the wavenumber increases. At fixed amplitude, a larger $k_a$ reduces $\phi_{a1}/k_a$ and shortens the radial decay length. At quadratic order, \Eqref{eq:hsmall} gives $\mathrm{tr}(h-\mathbf{1})=-\frac{z^2}{2}\sum_a\phi_{a1}^2e^{-2k_az}+O(\phi^4)$ and hence $L_{\rm eff}/L=1-\frac{z^2}{4}\sum_a\phi_{a1}^2(1-k_az)e^{-2k_az}+O(\phi^4)$, where the order counts a common rescaling of the sources. Therefore, the effective radius does not depend on $\alpha$ at this order, while mixed contractions such as $d_{12}^2$ in \Eqref{eq:Pcoef} can give an angle dependence at higher orders.

\subsection{Anisotropic c-functions}

We probe the radial rotation of $h_{ij}(z)$ by three boundary observables, the strip entanglement entropy, the associated entropic $c$-function~\cite{Chu:2019uoh,Park:2018ebm}, and the two-point function of a heavy operator. Their dependence on the size and orientation of the boundary region carries information about the geometry at different radial scales~\cite{ChenEtAl:2025}. We set $L=1$ and use the constant-time metric
\be
ds^2=\frac{1}{z^2}\Big(dz^2+h_{ij}(z)\,dx^idx^j\Big).
\la{eq:slice}
\ee

The Ryu--Takayanagi formula gives the entanglement entropy as the area of the bulk minimal surface anchored at the entangling boundary, divided by $4G$~\cite{Ryu:2006bv,Ryu:2006ef,Nishioka:2009un}. We consider a strip of width $l$ and length $L_{\perp}\gg l$, whose width direction makes the angle $\vartheta$ with the $x$-axis. The coordinates $\xi$ and $s$ run along the width and the long side, respectively,
\be
x=\xi\cos\vartheta-s\sin\vartheta \quad\text{and}\quad y=\xi\sin\vartheta+s\cos\vartheta .
\ee
In these coordinates, the spatial metric has the components
\be
h_{\xi\xi}&=h_{xx}\cos^2\vartheta+2h_{xy}\sin\vartheta\cos\vartheta+h_{yy}\sin^2\vartheta,\\
h_{ss}&=h_{xx}\sin^2\vartheta-2h_{xy}\sin\vartheta\cos\vartheta+h_{yy}\cos^2\vartheta,\\
h_{\xi s}&=(h_{yy}-h_{xx})\sin\vartheta\cos\vartheta+h_{xy}\cos2\vartheta,
\la{eq:huu}
\ee
and $h_{\xi\xi}h_{ss}-h_{\xi s}^2=\mathrm{det}\,h$ does not depend on $\vartheta$. Because of the translational invariance along $s$, we can take the surface profile $z(\xi)$ together with a shift $s\to s+w(\xi)$. With $z'=dz/d\xi$ and $w'=dw/d\xi$, the induced metric becomes
\be
g_{\xi\xi}=\frac{z'^2+h_{\xi\xi}+2h_{\xi s}w'+h_{ss}w'^2}{z^2},\quad
g_{\xi s}=\frac{h_{\xi s}+h_{ss}w'}{z^2},\quad\text{and}\quad
g_{ss}=\frac{h_{ss}}{z^2},
\ee
and its determinant is
\be
g_{\xi\xi}g_{ss}-g_{\xi s}^2=\frac{1}{z^4}\Big(h_{ss}\,z'^2+h_{\xi\xi}h_{ss}-h_{\xi s}^2\Big)=\frac{1}{z^4}\Big(h_{ss}\,z'^2+\mathrm{det}\,h\Big).
\ee
Since the determinant does not depend on $w$, we set $w=0$. Then the entropy becomes
\be
S_\vartheta(l)=\frac{L_{\perp}}{4G}\int_{-l/2}^{l/2}d\xi\,\frac{\sqrt{\mathrm{det}\,h(z)+h_{ss}(z)\,z'^2}}{z^2}.
\la{eq:stripArea}
\ee
The area integrand has no explicit $\xi$ dependence, so it has the conserved quantity
\be
z'\frac{\partial\mathcal{A}}{\partial z'}-\mathcal{A}=-\frac{\mathrm{det}\,h}{z^2\sqrt{\mathrm{det}\,h+h_{ss}\,z'^2}}=-\frac{\sqrt{\mathrm{det}\,h_*}}{z_*^2},
\la{eq:stripConserved}
\ee
where $\mathcal{A}$ is the integrand of \Eqref{eq:stripArea}, $z_*$ is the turning point with $z'=0$, and $\mathrm{det}\,h_*=\mathrm{det}\,h(z_*)$. Solving this for $z'$ gives
\be
z'^2=\frac{\mathrm{det}\,h}{h_{ss}}\bigg(\frac{\mathrm{det}\,h\;z_*^4}{\mathrm{det}\,h_*\,z^4}-1\bigg),
\ee
and the strip width is
\be
l(z_*)=2\int_0^{z_*}dz\,\sqrt{\frac{h_{ss}}{\mathrm{det}\,h}}\;\bigg(\frac{\mathrm{det}\,h\;z_*^4}{\mathrm{det}\,h_*\,z^4}-1\bigg)^{-1/2}.
\la{eq:stripWidth}
\ee
The orientation enters this integral only through $h_{ss}$, the metric component along the long side. When we vary the width of an extremal surface, only the endpoint contribution fixed by \Eqref{eq:stripConserved} remains. This gives the first law of the strip
\be
\frac{\partial S_\vartheta}{\partial l}=\frac{L_{\perp}}{4G}\,\frac{\sqrt{\mathrm{det}\,h_*}}{z_*^2},
\la{eq:firstlawstrip}
\ee
which agrees with numerical finite differences of the area. Since $h_{ij}\to\delta_{ij}$ near the boundary, the divergence $2L_{\perp}/(4G\epsilon)$ at the cutoff $z=\epsilon$ does not depend on $\vartheta$.

At leading order in a weak anisotropy, the $\vartheta$ dependence is a quadratic form in the width direction,
\be
S_\vartheta=S_{xx}\cos^2\vartheta+2S_{xy}\sin\vartheta\cos\vartheta+S_{yy}\sin^2\vartheta .
\ee
Therefore, we can extract a three-direction estimator from the following strips,
\be
\begin{gathered}
S_{xx}=S_{0^\circ},\quad S_{yy}=S_{90^\circ},\quad\text{and}\quad S_{xy}=S_{45^\circ}-\frac{1}{2}\big(S_{xx}+S_{yy}\big),\\
\tan2\theta_{EE}(l)=\frac{2S_{xy}}{S_{xx}-S_{yy}} .
\end{gathered}
\la{eq:Sij}
\ee
The divergence cancels in $S_{xx}-S_{yy}$ and $S_{xy}$, so $\theta_{EE}(l)$ is finite. Beyond leading order, however, higher angular harmonics prevent \Eqref{eq:Sij} from defining an exact rank-two tensor. For example, let $Q(\vartheta)$ denote an angular profile, such as $S_\vartheta$ above or $c_\vartheta$ and $\sigma_{\rm reg}$ below. Then $Q(\vartheta)=q_0+q_{2c}\cos2\vartheta+q_{2s}\sin2\vartheta+q_{4c}\cos4\vartheta$ gives $Q_{xy}=q_{2s}-2q_{4c}$. A rotation-covariant quadrupole direction can be defined by $Q_2=\pi^{-1}\int_0^\pi d\vartheta\,Q(\vartheta)e^{2i\vartheta}$ and $\theta_Q^{(2)}=\tfrac12\arg Q_2$ modulo $\pi$, and this direction is undefined at $Q_2=0$. The angle-independent divergence also cancels in $Q_2$. At leading order, the three-direction estimator agrees with this direction, while resolving the higher harmonics requires a full angular analysis. All numerical probe angles reported below use the three-direction estimator in the fixed UV frame.

Following Chu and Giataganas~\cite{Chu:2019uoh}, we define an entropic $c$-function from the width derivative,
\be
c_\vartheta(l)=\mathcal{N}\,\frac{l^2}{L_{\perp}}\,\frac{\partial S_\vartheta}{\partial l}=\frac{\mathcal{N}}{4G}\,\frac{l^2\sqrt{\mathrm{det}\,h_*}}{z_*^2},
\ee
where we use \Eqref{eq:firstlawstrip} in the second equality. For Lorentz-violating and anisotropic flows, the monotonicity of such $c$-functions requires extra conditions on the background~\cite{Cremonini:2013ipa,Chu:2019uoh,Ghasemi:2019xrl}. Therefore, we use $c_\vartheta$ only as a diagnostic of the anisotropy and do not assume a monotonicity theorem for the rotating background. In pure AdS$_4$ with $h_{ij}=\delta_{ij}$, substituting $z=z_*v$ into \Eqref{eq:stripWidth} gives
\be
l=2z_*\int_0^1dv\,\frac{v^2}{\sqrt{1-v^4}}=c_1\,z_* \quad\text{with}\quad c_1=\frac{2\sqrt{\pi}\,\Gamma(3/4)}{\Gamma(1/4)}\simeq1.198,
\ee
so $c_\vartheta=c_{UV}=\mathcal{N} c_1^2/(4G)$ does not depend on $l$. With this normalization, we obtain
\be
c_\vartheta(l)=\Big(\frac{l}{c_1\,z_*}\Big)^2\sqrt{\mathrm{det}\,h_*}\;c_{UV} .
\la{eq:cfunc}
\ee
For a wide strip, the turning point lies in the IR region where $h_{ij}\to h_{\infty,ij}$. In this case, \Eqref{eq:stripWidth} gives $l=c_1\,z_*\sqrt{h_{\infty,ss}/\mathrm{det}\,h_\infty}$ and
\be
\frac{c_\vartheta(l)}{c_{UV}}\;\longrightarrow\;\frac{h_{\infty,ss}}{\sqrt{\mathrm{det}\,h_\infty}} \quad\text{for}\quad l\to\infty .
\ee
Therefore, the IR $c$-function is largest when the long side lies along the major axis of $h_\infty$, which is perpendicular to the width direction. A similar orientation dependence of the IR $c$-function was found in boomerang flows with a fixed anisotropic direction~\cite{Hoyos:2020zeg}. In the present model, the new feature is that the preferred direction itself rotates between the UV and the IR. For a narrow strip, the leading direction-dependent correction is $z^3h^{(3)}_{ij}$. Through $h_{ss}$ in \Eqref{eq:stripWidth}, this correction makes a strip whose long side lies along the major axis of $h^{(3)}$ wider at fixed $z_*$. If we define $c_{xx}$, $c_{yy}$ and $c_{xy}$ by the same prescription as in \Eqref{eq:Sij}, the limiting directions are the UV and IR metric axes rotated by $90^\circ$. Since the IR angular dependence is exactly quadratic, we find
\be
&\tan2\theta_c(l)=\frac{2c_{xy}}{c_{xx}-c_{yy}},\\
&\theta_c(l)\to\theta_{UV}-90^\circ \quad\text{for}\quad l\to0,\\
&\theta_c(l)\to\theta_{IR}-90^\circ \quad\text{for}\quad l\to\infty.
\la{eq:thetac}
\ee
The $90^\circ$ shift appears because $\vartheta$ is defined along the width while $h_{ss}$ describes the long side. We compare the numerical probe angles in the next subsection.

\subsection{Heavy operator correlation}

As an independent probe, we consider a scalar operator with a large scaling dimension $\Delta$. Its two-point function is approximated by the length of the shortest bulk geodesic connecting the two insertion points~\cite{Balasubramanian:1999zv,Louko:2000tp,Park:2022abi,Kim:2023fbr},
\be
\langle O(X)\,O(0)\rangle\sim e^{-\Delta\,\sigma_{\rm reg}(X)} \quad\text{for}\quad \Delta\gg1,
\la{eq:2pt}
\ee
where $\sigma_{\rm reg}$ is the finite part of the geodesic length $\sigma(X)$ on the slice \Eqref{eq:slice}, with the endpoints $x^i=0$ and $x^i=X^i$ at the cutoff $z=z_c$. If we parametrize the geodesic by $z$ with $\dot x^i=dx^i/dz$, its length is
\be
\sigma=\int\frac{dz}{z}\sqrt{1+h_{ij}\dot x^i\dot x^j}.
\ee
The integrand does not depend on $x^i$, so the momenta
\be
p_i=\frac{h_{ij}\dot x^j}{z\sqrt{1+h_{kl}\dot x^k\dot x^l}}
\ee
are constant along the geodesic. Defining $P^2(z)=h^{ij}(z)p_ip_j$ with the inverse metric $h^{ij}$, we find $h_{kl}\dot x^k\dot x^l=z^2P^2/(1-z^2P^2)$ and hence
\be
\dot x^i=\frac{z\,h^{ij}(z)\,p_j}{\sqrt{1-z^2P^2(z)}} \quad\text{and}\quad d\sigma=\frac{dz}{z\sqrt{1-z^2P^2(z)}} .
\ee
The turning point satisfies $z_*^2P^2(z_*)=1$. Then the endpoint separation and the length are
\be
X^i=2\int_0^{z_*}dz\,\frac{z\,h^{ij}(z)\,p_j}{\sqrt{1-z^2P^2(z)}},\quad
\sigma=2\int_{z_c}^{z_*}\frac{dz}{z\sqrt{1-z^2P^2(z)}},\quad\text{and}\quad
\frac{\partial\sigma}{\partial X^i}=p_i .
\la{eq:geodesic}
\ee
The last relation is the Hamilton--Jacobi relation for the endpoint. Although $p_i$ is conserved, the horizontal tangent $\dot x^i\propto h^{ij}(z)p_j$ changes its direction along the geodesic. In pure AdS$_4$, we have $P=|p|$, $z_*=1/|p|$ and $|X|=2z_*$, and the length $\sigma=2\ln(|X|/z_c)$ reproduces $\langle OO\rangle\sim|X|^{-2\Delta}$. Since the metric is asymptotically isotropic, the divergence in $\sigma=-2\ln z_c+\sigma_{\rm reg}$ does not depend on the orientation. As for the strip, we extract a three-direction estimator,
\be
\begin{gathered}
\sigma_{xx}=\sigma_{\rm reg}(|X|\hat x),\quad \sigma_{yy}=\sigma_{\rm reg}(|X|\hat y),\quad\text{and}\quad \sigma_{xy}=\sigma_{\rm reg}\big(|X|\hat n_{45^\circ}\big)-\frac{1}{2}\big(\sigma_{xx}+\sigma_{yy}\big),\\
\tan2\theta_G(|X|)=\frac{2\sigma_{xy}}{\sigma_{xx}-\sigma_{yy}} .
\end{gathered}
\la{eq:thetaG}
\ee

\begin{figure}[t]
\centering
\begin{subfigure}[b]{0.48\textwidth}
\centering
\includegraphics[width=\textwidth]{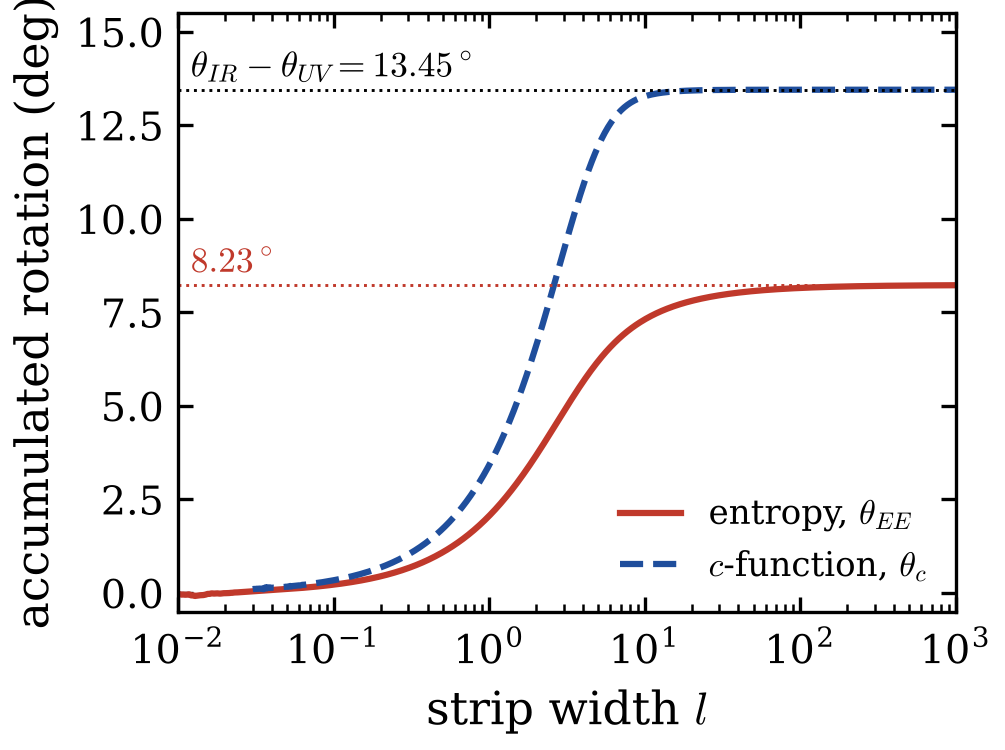}
\caption{strip width $l$}
\label{fig:probes_a}
\end{subfigure}
\hfill
\begin{subfigure}[b]{0.48\textwidth}
\centering
\includegraphics[width=\textwidth]{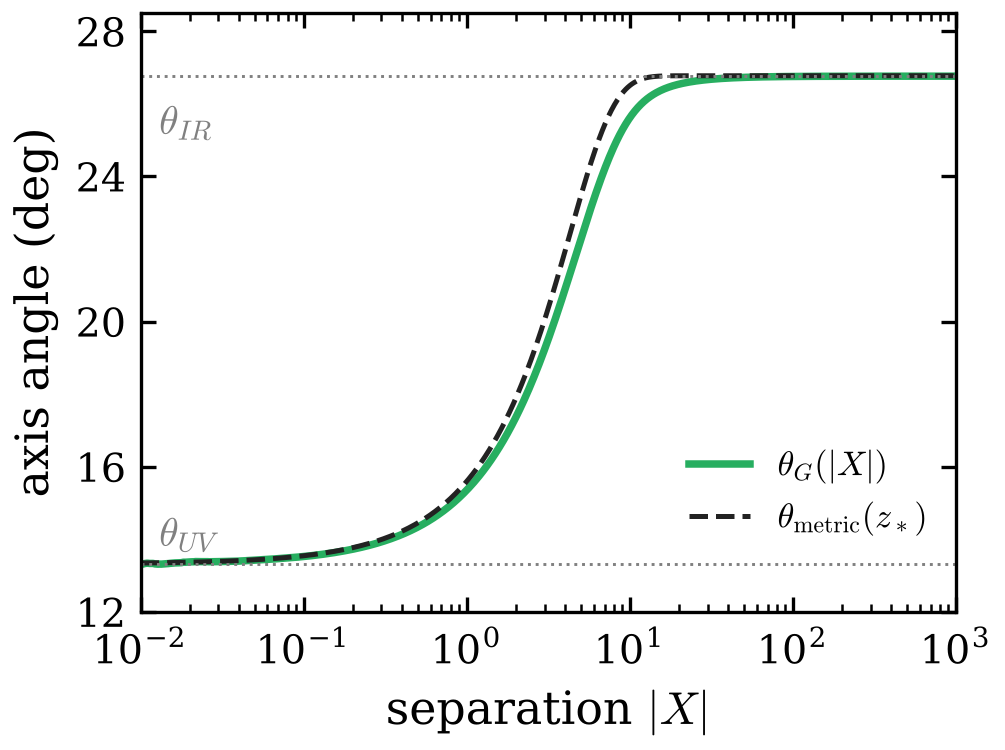}
\caption{separation $|X|$}
\label{fig:probes_b}
\end{subfigure}
\caption{Boundary probes for the solution in \Figref{fig:T0metric}. (a) Accumulated rotation of the three-direction estimators for the strip entropy, $\theta_{EE}(l)-\theta_{EE}(0)$ (solid), and for the entropic $c$-function, $\theta_c(l)-\theta_c(0)$ (dashed). Their limiting rotations are $8.23^\circ$ and $13.45^\circ$, respectively, and the latter is equal to the metric twist. (b) Geodesic estimator $\theta_G(|X|)$ from \Eqref{eq:thetaG} (solid) and the metric angle $\theta_{\rm metric}(z_*)$ at the turning point (dashed). The UV and IR metric angles are $13.32^\circ$ and $26.77^\circ$, and the IR estimator differs from the latter by $0.01^\circ$.}
\label{fig:probes}
\end{figure}

At small separations, the geodesic stays near the boundary. The leading direction-dependent correction is obtained by integrating $z^3h^{(3)}_{ij}$ along the undeformed semicircle $z^2+x^2=(|X|/2)^2$ oriented along $\hat n=X/|X|$,
\be
\delta\sigma=\frac{h^{(3)}_{nn}}{|X|}\int_{-|X|/2}^{|X|/2}dx\,\Big(\frac{|X|^2}{4}-x^2\Big)^{3/2}=\frac{3\pi}{128}\,h^{(3)}_{nn}\,|X|^3 \quad\text{with}\quad h^{(3)}_{nn}=\hat n\cdot h^{(3)}\cdot\hat n .
\ee
Thus, $\theta_G\to\theta_{UV}$ at small separations, and there is no $90^\circ$ shift because the separation itself defines the probe direction. At large separations, $p\sim1/|X|$ is small and the geodesic crosses the UV and intermediate regions almost radially, which gives a direction-independent constant at leading order. In the IR, the coordinate transformation $x\to h_\infty^{1/2}x$ brings the spatial metric to the AdS form. Then the effective separation is $\sqrt{X\cdot h_\infty\cdot X}$, so we obtain
\be
\sigma_{\rm reg}\simeq2\ln|X|+\ln\big(\hat n\cdot h_\infty\cdot\hat n\big)+{\rm const} \quad\text{for}\quad |X|\to\infty .
\ee
The exact extrema of $\ln(\hat n\cdot h_\infty\cdot\hat n)$ lie along the eigenvectors of $h_\infty$. For the solution in \Figref{fig:T0metric}, the three-direction estimator \Eqref{eq:thetaG} differs from $\theta_{IR}$ by $0.01^\circ$. This difference is a bias of the estimator caused by higher harmonics, not a physical mismatch of the IR axes.

Along a holographic RG flow, the entanglement entropy and the two-point function can respond differently to the same deformation~\cite{Park:2020nvo}. We compare the three probes in \Figref{fig:probes}. For a wide strip, the nearly vertical part of the surface has the area element $dz\,\sqrt{h_{ss}(z)}/z^2$. Its orientation dependence accumulates over the intermediate geometry and produces an $l$-independent anisotropic term, while the anisotropic contribution near the turning point decreases as $1/l$. As a result, the entropy estimator of the representative solution saturates after a rotation of $8.23^\circ$, while the metric twist is $13.45^\circ$. Taking the derivative with respect to $l$ removes the constant term. Then the strip first law fixes the $c$-function at the turning point, and its limiting orientation $\theta_{IR}-90^\circ$ gives the same accumulated rotation as the metric. For a geodesic, on the other hand, the radial length element $d\sigma=dz/z$ does not depend on $h_{ij}$. Therefore, its leading IR orientation dependence is set by the region near the turning point, and its exact extremal directions align with the IR metric axes up to the estimator bias described above.

\section{Finite temperature solutions}
\label{sec:finitetemp}

We now extend the zero-temperature solutions to black branes and study how the temperature changes the radial twist. We also compare the thermodynamic and holographic determinations of the boundary stress tensor, and relate its principal axis to the radial twist at fixed scalar sources and wavevectors.

For the near-horizon expansion, we introduce $\delta=1-z/z_h$ and write
\be
a(\delta)&=\delta^2\kappa^2\Big[1-\delta-\frac{1}{12}\Big(1-2\sum_a\phi_{h,a}^2\,\tilde q_a^2\Big)\delta^2+O(\delta^4)\Big],\\
h_{ij}(\delta)&=h_{h,ij}\,(1-2\delta)+\frac{1}{2}\Big[\Big(5+\sum_a\phi_{h,a}^2\Big)h_{h,ij}-\sum_a\phi_{h,a}^2\,\tilde k_{a,i}\tilde k_{a,j}\Big]\delta^2\\
&\quad-\frac{1}{2}\Big[\Big(3+\sum_a\phi_{h,a}^2\Big)h_{h,ij}-\sum_a\phi_{h,a}^2\,\tilde k_{a,i}\tilde k_{a,j}\Big]\delta^3+O(\delta^4),\\
\phi_a(\delta)&=\phi_{h,a}\Big[1+\frac{\tilde q_a^2-2}{4}\big(\delta^2+\delta^3\big)+O(\delta^4)\Big],
\la{eq:IRdelta}
\ee
where $z=z_h(1-\delta)$, $\tilde k_a=k_az_h$ and $\tilde q_a^2=\tilde k_a\cdot h_h^{-1}\cdot\tilde k_a$, with $h_{h,ij}=h_{ij}(z_h)$ and $\phi_{h,a}=\phi_a(z_h)$. \Eqref{eq:IRdelta} shows the terms up to $\delta^3$, and the $\delta^3$ term in the bracket of $a$ vanishes. In the numerical integration, we also keep the $\delta^4$ terms of $a$, $h_{ij}$ and $\phi_a$. In terms of the proper radial distance $\rho=-\ln(1-\delta)$ from the horizon, $a/z^2$, $h_{ij}/z^2$ and $\phi_a$ are even in $\rho$ up to $O(\rho^3)$, as required by regularity at the horizon. The expansion contains seven constants, $h_{h,xx}$, $h_{h,xy}$, $h_{h,yy}$, $\phi_{h,1}$, $\phi_{h,2}$, $\kappa$ and $z_h$. At fixed sources and wavevectors, the UV conditions, including the time normalization $a(0)=1$, determine the horizon data. The remaining parameter $z_h$ labels the temperature
\be
T=\frac{\kappa}{2\pi z_h} .
\la{eq:Ts}
\ee

We construct the solutions by shooting~\cite{Dias:2015nua} with the UV expansion of Sec.~\ref{sec:zerotemp}. As $T$ decreases, the solutions approach the zero-temperature solution over a wider radial range.

\begin{figure}[t]
\centering
\begin{subfigure}[b]{0.48\textwidth}
\centering
\includegraphics[width=\textwidth]{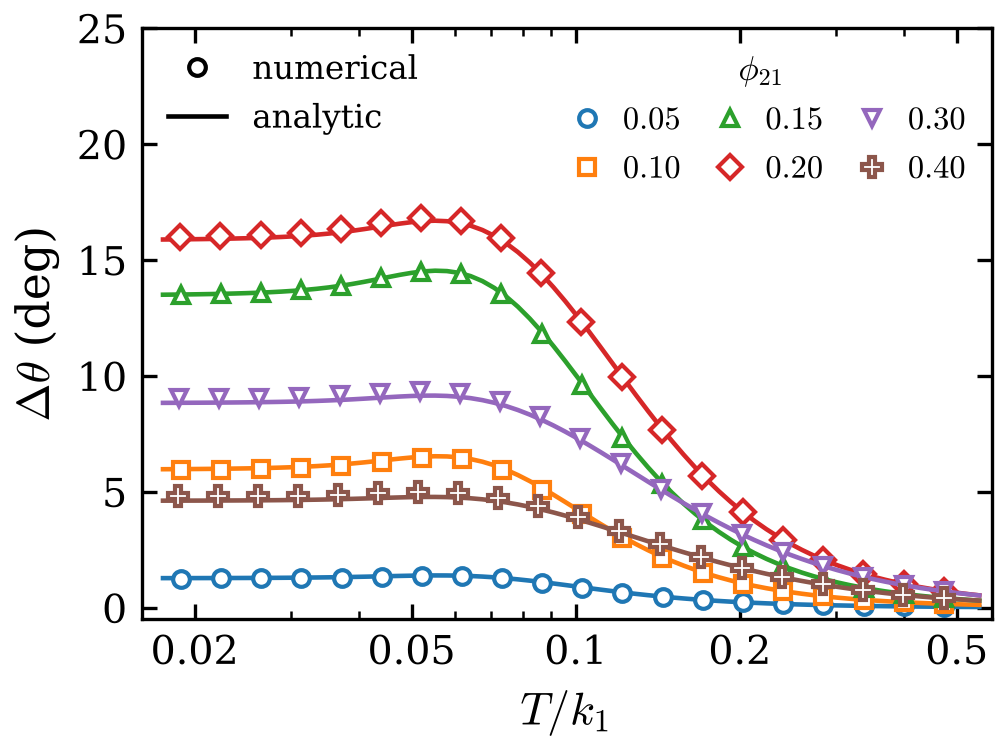}
\caption{source amplitude $\phi_{21}$}
\label{fig:thermotwist_a}
\end{subfigure}
\hfill
\begin{subfigure}[b]{0.48\textwidth}
\centering
\includegraphics[width=\textwidth]{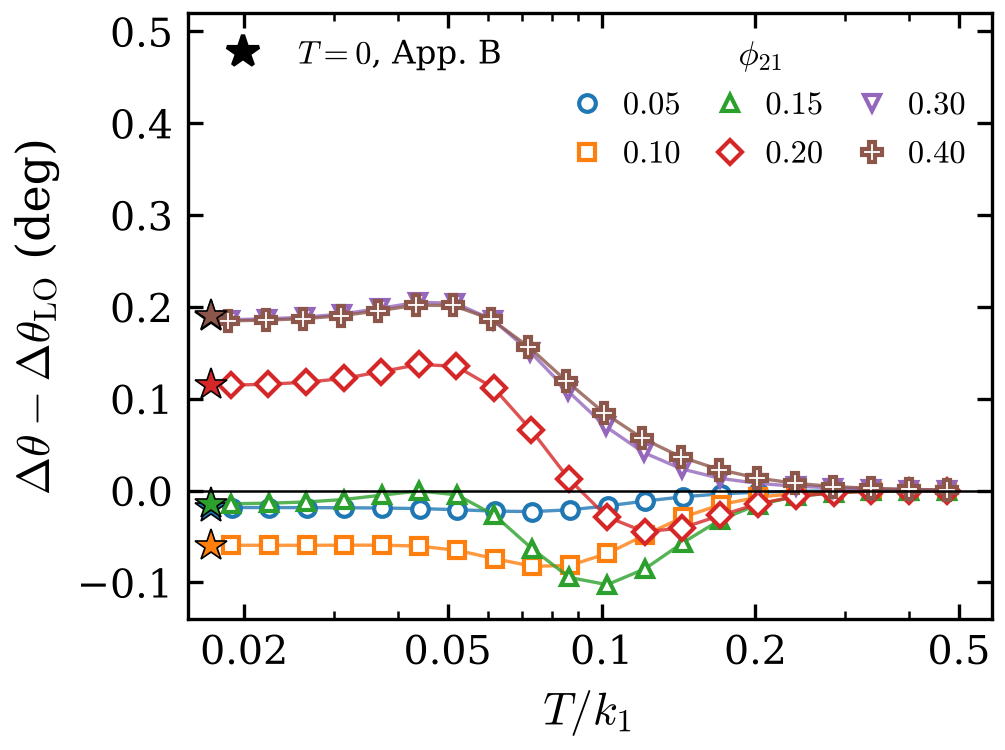}
\caption{nonlinear correction}
\label{fig:thermotwist_b}
\end{subfigure}
\caption{Twist $\Delta\theta=\theta_{\rm hor}-\theta_{UV}$ at finite temperature for $\phi_{11}=0.2$, $k_1=1$, $k_2=0.8$, $\alpha=\pi/3$ and $\phi_{21}=0.05$--$0.4$. (a) Symbols are the full numerical black-brane solutions, and lines are the analytic twist formula of Sec.~\ref{sec:thermotwist}, the weights \Eqref{eq:WT} inserted in \Eqref{eq:dtheta}, with no fitted parameter. (b) Deviation $\Delta\theta-\Delta\theta_{\rm LO}$ of the numerical twist from the analytic formula. Stars mark the zero-temperature deviation obtained from the quartic-order weights of App.~\ref{app:quartic}.}
\label{fig:thermotwist}
\end{figure}

\Figref{fig:thermotwist} shows the twist $\Delta\theta=\theta_{\rm hor}-\theta_{UV}$ as a function of temperature. For the benchmark, the twist starts from its zero-temperature value $13.45^\circ$, increases to a maximum of $14.53^\circ$ near $T/k_1\simeq0.055$, and then decreases as $T^{-2}$. As the horizon approaches the boundary, the exterior geometry spans a shorter radial interval over which the axes can rotate. The same nonmonotonic form appears when we change the source amplitude or the wavenumber. For $(\phi_{11},\phi_{21})=(0.2,0.15)$ and $k_2/k_1=0.5$--$2$, the twist has the opposite sign for $k_2>k_1$. For $(\phi_{11},\phi_{21})=(0.20,0.30)$, for example, the twist reaches its maximum $9.35^\circ$ near $T/k_1\simeq0.054$. In Sec.~\ref{sec:thermotwist}, we derive an analytic formula for this temperature dependence. The lines in \Figsubref{fig:thermotwist}{a} show this formula, which follows the numerical twist over the whole temperature range. \Figsubref{fig:thermotwist}{b} shows the remaining deviation, which is at most $0.21^\circ$. At low temperature, it approaches the nonlinear correction at $T=0$ obtained from the quartic-order weights of App.~\ref{app:quartic}, and it vanishes at high temperature.

\subsection{Thermodynamic twist}
\label{sec:thermotwist}

In this subsection, we explain at leading order in the sources why the twist in \Figref{fig:thermotwist} first grows and then disappears. Each lattice deforms the metric in its own direction, and the size of this deformation at each radius follows the profile of its scalar. At each radius, the principal axes are fixed by the ratio of the two deformations. The twist is the change of this ratio between the boundary and the horizon. The two scalars decay on different length scales, $1/k_1$ and $1/k_2$, so the ratio changes with the radius, and temperature controls how much of this change lies outside the horizon.

We first write the black brane, then solve for the scalars on it, then find how they deform the metric, and finally read off the angles at the two ends.

For the nonlinear numerics, the Fefferman--Graham gauge \Eqref{eq:metric ansatz} is convenient. For the analysis below, the usual Schwarzschild coordinate $r$ is simpler. We write the metric as
\be
ds^2=\frac{1}{r^2}\Big[-B\,e^{-\chi}dt^2+\frac{dr^2}{B}+\big(\delta_{ij}+H_{ij}\big)dx^idx^j\Big],\qquad B=b+\delta B,\qquad b=1-\frac{r^3}{r_h^3},
\la{eq:BBschw}
\ee
where $H_{ij}$ is traceless. The functions $\chi$, $\delta B$ and $H_{ij}$ describe the back-reaction of the scalars and are of second order in the sources. Without them, \Eqref{eq:BBschw} is the planar AdS$_4$-Schwarzschild black brane, whose temperature is
\be
T=\frac{3}{4\pi r_h}.
\la{eq:TBB}
\ee
The coordinate $r$ is related to the coordinate $z$ of \Eqref{eq:metric ansatz} by $r^3=z^3\big/\big(1+z^3/z_h^3\big)^2$, with $z_h^3=4r_h^3$. Both coordinates describe the same boundary and the same horizon, so the boundary and horizon angles below are the same in both.

At first order, each scalar moves on the fixed black brane and obeys
\be
r^4\,\partial_r\Big(\frac{b\,\phi_a'}{r^2}\Big)+\big(2-k_a^2r^2\big)\phi_a=0 .
\la{eq:KGBB}
\ee
Close to the boundary, $b\simeq1$ and \Eqref{eq:KGBB} reduces to the zero-temperature equation \Eqref{eq:KGAdS}, so $\phi_a$ starts as the familiar profile $\phi_{a1}r\,e^{-k_ar}$. Near the horizon, the factor $b$ takes over and only one solution is regular there. To solve \Eqref{eq:KGBB} once and for all, we measure the radius in units of $r_h$. With $u=r/r_h$ and $v_a=k_ar_h$, the regular solution $\psi_a(u)$ with $\psi_a(1)=1$ depends only on $v_a$ and behaves as $\psi_a\simeq N_au$ near the boundary. Since \Eqref{eq:KGBB} is linear, we fix the source by rescaling,
\be
\phi_a(r)=\frac{\phi_{a1}r_h}{N_a}\,\psi_a\Big(\frac{r}{r_h}\Big),
\la{eq:phinorm}
\ee
so that $\phi_a\simeq\phi_{a1}r$ near the boundary and $\phi_a(r_h)=\phi_{a1}r_h/N_a$. Without the lattice term, $\psi=u^2\,{}_2F_1\big(\tfrac23,\tfrac23;1;1-u^3\big)$ and $N=\Gamma(\tfrac13)/\Gamma(\tfrac23)^2$. With the lattice term, \Eqref{eq:KGBB} has no closed-form solution, but it is a single linear equation that is easily integrated.

At second order, the scalars deform the metric. The stress tensor contains only $\Phi_a\bar\Phi_a$, so each lattice contributes on its own and the contributions add. Part of the deformation is isotropic. It is described by $\chi$ and $\delta B$, which change the temperature and the entropy, and we give it in App.~\ref{app:pert}. The isotropic part multiplies $\delta_{ij}$ and does not rotate the axes. The rest is the traceless part $H_{ij}$ of the spatial metric. The traceless part of the spatial Einstein equations reads
\be
\partial_r\Big(\frac{b\,H_{ij}'}{r^2}\Big)=-\frac{2}{r^2}\sum_a\phi_a^2\Big(k_{a,i}k_{a,j}-\frac12k_a^2\,\delta_{ij}\Big) .
\la{eq:HijBB}
\ee
This is the equation of a massless field sourced by the gradient energy of the scalars. It is linear in $H_{ij}$, and each lattice enters through a fixed tensor $k_{a,i}k_{a,j}-\frac12k_a^2\delta_{ij}$ times a radial function. Therefore, the solution is a sum of the same tensors,
\be
H_{ij}(r)=\sum_aH_a(r)\Big(k_{a,i}k_{a,j}-\frac12k_a^2\,\delta_{ij}\Big),
\la{eq:Hdecomp}
\ee
where $H_a(r)$ stretches space along $\boldsymbol k_a$ and obeys
\be
\partial_r\Big(\frac{b\,H_a'}{r^2}\Big)=-\frac{2\phi_a^2}{r^2} .
\la{eq:HBB}
\ee
At $T=0$, \Eqref{eq:HBB} reduces to the $G$ equation below \Eqref{eq:FG}, with $H_a=\phi_{a1}^2\big[G(0,k_a)-G(r,k_a)\big]$. Two conditions fix the solution. First, $H_a(0)=0$, so that the boundary metric stays flat and isotropic. Second, $H_a$ is regular at the horizon, where $b$ vanishes, so that $bH_a'/r^2$ vanishes at $r=r_h$. With these, one integration of \Eqref{eq:HBB} gives
\be
H_a'(r)=\frac{2r^2}{b(r)}\int_r^{r_h}dr'\,\frac{\phi_a^2(r')}{r'^2} .
\la{eq:Hprime}
\ee
Thus $H_a$ grows wherever its scalar is large, and stops growing where the scalar has decayed.

At each radius, the principal axes of $\delta_{ij}+H_{ij}$ make the angle $\tan(2\theta)=2H_{xy}/(H_{xx}-H_{yy})$ with the $x$-axis. With $\boldsymbol k_1=k_1(1,0)$ and $\boldsymbol k_2=k_2(\cos\alpha,\sin\alpha)$, \Eqref{eq:Hdecomp} gives $H_{xy}=\frac12k_2^2H_2\sin2\alpha$ and $H_{xx}-H_{yy}=k_1^2H_1+k_2^2H_2\cos2\alpha$. Therefore, the angle at each radius is given by \Eqref{eq:tan2theta} with the weights
\be
W_a(r)=k_a^2H_a(r) .
\la{eq:thetar}
\ee
This contains the whole mechanism. The angle depends only on the ratio $\Theta(r)=W_1(r)/W_2(r)$ of the two deformations. When the two scalars have the same profile, $\Theta$ is constant and the axes do not rotate. When they decay on different scales, $\Theta$ changes with $r$ and the axes rotate. The deformation itself is small, of second order in the sources, but the overall size of the sources cancels in $\Theta$, so the angles and the twist are not small.

The angle at an intermediate radius depends on the choice of the radial coordinate, but the angles at the two ends are physical. At the boundary, $\theta(0)=\theta_{UV}$ is the axis of the stress tensor $\langle T_{ij}\rangle$. At the horizon, $\theta(r_h)=\theta_{\rm hor}$ is the axis of the horizon metric.

To evaluate the two ends, we only need the boundary and horizon values of $H_a$. Near the boundary, \Eqref{eq:Hprime} gives $H_a\simeq\frac23r^3\int_0^{r_h}dr\,\phi_a^2/r^2$, which collects the scalar profile over the whole exterior with equal weight. The horizon value $H_a(r_h)$ integrates $H_a'$ once more, and the factor $1/b$ in \Eqref{eq:Hprime} gives more weight to the region near the horizon. Using \Eqref{eq:phinorm}, we write the two values as
\be
H_a(r)\simeq\frac23\,\phi_{a1}^2\,r_h\,\mathcal I(v_a)\,r^3\quad(r\to0)\quad\text{and}\quad
H_a(r_h)=\phi_{a1}^2\,r_h^4\,\mathcal G(v_a),
\la{eq:hweightsT}
\ee
where
\be
\mathcal I(v)=\int_0^1\frac{du}{u^2}\Big(\frac{\psi}{N}\Big)^2
\quad\text{and}\quad
\mathcal G(v)=\frac23\int_0^1\frac{du}{u^2}\Big(\frac{\psi}{N}\Big)^2\big[-\ln(1-u^3)\big]
\la{eq:IG}
\ee
depend only on $v=kr_h$. Inserting \Eqref{eq:hweightsT} in \Eqref{eq:thetar}, we obtain the UV and horizon weights, up to factors common to both lattices,
\be
W^{UV}_a(T)=\phi_{a1}^2k_a^2\,\mathcal I(k_ar_h) \quad\text{and}\quad W^{\rm hor}_a(T)=\phi_{a1}^2k_a^2\,\mathcal G(k_ar_h) .
\la{eq:WT}
\ee
The twist $\Delta\theta(T)=\theta_{\rm hor}-\theta_{UV}$ is \Eqref{eq:dtheta} with $\Theta_{UV}(T)=W^{UV}_1/W^{UV}_2$ and with $\Theta_{IR}$ replaced by $\Theta_{\rm hor}(T)=W^{\rm hor}_1/W^{\rm hor}_2$. These analytic formulas give the lines in \Figref{fig:thermotwist}. Temperature enters only through $v_a=k_ar_h$, that is, through the ratio of the thermal length $r_h\propto1/T$ to the decay length $1/k_a$ of each scalar. We now look at the two limits.

At low temperature, $r_h\gg1/k_a$, and the scalars decay long before the horizon and see only the zero-temperature geometry. Then $v\,\mathcal I\to\frac12$ and $v^4\mathcal G\to\frac14$, and the weights \Eqref{eq:WT} reduce to those in \Eqref{eq:weights} with $\phi_{IR,a1}=\phi_{a1}$. The first thermal effect comes from $b=1-\varepsilon r^3$ with $\varepsilon=r_h^{-3}$, evaluated where the scalar lives, $r\sim1/k_a$. To first order in $\varepsilon$, the scalar profile is elementary,
\be
\phi_a=\phi_{a1}\Big[r+\varepsilon\,\frac{r^2\big(1+k_ar+2k_a^2r^2-k_a^3r^3\big)}{8k_a^2}+O(\varepsilon^2)\Big]e^{-k_ar} .
\la{eq:philowT}
\ee
The correction starts at $r^2$, so it does not change the source. Inserting \Eqref{eq:philowT} in \Eqref{eq:IG}, with $-\ln(1-u^3)=u^3+\frac{u^6}{2}+\cdots$, we obtain
\be
\mathcal I(v)=\frac{1}{2v}\Big(1+\frac{1}{4v^3}+\cdots\Big)\quad\text{and}\quad
\mathcal G(v)=\frac{1}{4v^4}\Big(1+\frac{29}{8v^3}+\cdots\Big).
\la{eq:IGlow}
\ee
Both endpoint angles therefore approach their zero-temperature values as $T^3$. The horizon weight is $29/2$ times more sensitive to temperature than the UV weight, so, for these benchmarks, the twist at low temperature changes mainly through the horizon angle. Using \Eqref{eq:TBB}, the ratio of the two weights becomes
\be
\ln\frac{\Theta_{UV}}{\Theta_{\rm hor}}\simeq3\ln\frac{k_1}{k_2}+8\pi^3T^3\Big(\frac{1}{k_2^3}-\frac{1}{k_1^3}\Big).
\la{eq:ratiolow}
\ee
The thermal term has the same sign as the zero-temperature term. As the temperature rises, the horizon weight moves further away from the UV weight, and, for these benchmarks, the twist grows. This is the initial rise in \Figref{fig:thermotwist}. Expanding \Eqref{eq:dtheta}, we find
\be
\Delta\theta(T)\simeq\Delta\theta(0)+\Big[\frac{29}{8}\,\Theta_{IR}\frac{d\theta}{d\Theta}\Big|_{\Theta_{IR}}-\frac14\,\Theta_{UV}\frac{d\theta}{d\Theta}\Big|_{\Theta_{UV}}\Big]\frac{64\pi^3}{27}\Big(\frac{1}{k_1^3}-\frac{1}{k_2^3}\Big)T^3
\la{eq:dthetalow}
\ee
in radians, where $\Theta_{UV}$ and $\Theta_{IR}$ are the zero-temperature values and $\theta(\Theta)$ is the angle given by \Eqref{eq:tan2theta}.

At high temperature, $r_h\ll1/k_a$, and the horizon cuts off the scalars before the lattice factor $e^{-k_ar}$ matters. Both scalars then have the same thermal profile, and only their gradient energies $\phi_{a1}^2k_a^2$ tell them apart. The two ends then see the same weights, $\Theta_{UV},\Theta_{\rm hor}\to\Theta_0=\phi_{11}^2k_1^2/(\phi_{21}^2k_2^2)$, and the twist disappears. Expanding in $v^2$, $\mathcal I=\mathcal I_0(1+c_Iv^2)$ and $\mathcal G=\mathcal G_0(1+c_Gv^2)$ with $c_I\simeq-0.488$ and $c_G\simeq-0.857$, we obtain
\be
\Delta\theta(T)\simeq(c_G-c_I)\,\Theta_0\frac{d\theta}{d\Theta}\Big|_{\Theta_0}(k_1^2-k_2^2)\,\frac{9}{16\pi^2T^2} .
\la{eq:dthetahigh}
\ee
This is the $T^{-2}$ tail in \Figref{fig:thermotwist}. As at $T=0$, it vanishes for $k_1=k_2$.

Between the two limits, the twist in \Figref{fig:thermotwist} first grows by \Eqref{eq:ratiolow} and then decreases by \Eqref{eq:dthetahigh}. The initial growth requires that the first term in the bracket of \Eqref{eq:dthetalow} is larger in magnitude than the second. This holds for our solutions, but not for all sources and wavevectors. The turnover occurs when the horizon reaches the region where the scalar with the longer decay length still contributes. In our solutions, the peak lies between $T_{\rm peak}=0.066\,\min(k_1,k_2)$ and $0.079\,\min(k_1,k_2)$, that is, for each solution the peak lies at $r_h=(3.3\pm0.3)/\min(k_1,k_2)$.

\subsection{Black hole thermodynamics}
\label{sec:thermo}

The Bekenstein--Hawking entropy is the horizon area divided by $4G$~\cite{Bekenstein:1973ur,Hawking:1975vcx,Gibbons:1976ue,Hawking:1982dh,Witten:1998zw}. For the planar horizon, the entropy per unit coordinate area is
\be
s(T)=\frac{\sqrt{\mathrm{det}\,g_{h,ij}}}{4G}=\frac{L^2}{4Gz_h^2}\sqrt{\mathrm{det}\,h_{h,ij}} .
\la{eq:entropydensity}
\ee
At fixed scalar sources and lattice parameters, the regular zero-temperature solution fixes $E_0=f_0$ in the counterterm scheme \Eqref{eq:counterterm}. From \Eqref{eq:Tren}, we have $E_0=-3a_3^{(0)}-2\sum_a\phi_{a1}\phi_{a2}^{(0)}$, where the superscript $(0)$ denotes this solution. Then the first law determines the energy density $E_{\rm th}$~\cite{Park:2016slj}, and the other thermodynamic quantities follow as
\be
&E_{\rm th}(T)=E_0+\int_{0}^{T}T'\,ds(T'),\quad f(T)=E_{\rm th}-Ts,\\ &C_v=T\frac{ds}{dT},\quad\text{and}\quad P_{\rm iso}=-\left(\frac{\partial F}{\partial V}\right)_T=-f .
\la{eq:thermo}
\ee
The free-energy density also defines the lattice stress tensor
\be
\Pi_{ij}^L=k_{1i}\frac{\partial f}{\partial k_{1j}}+k_{2i}\frac{\partial f}{\partial k_{2j}} ,
\la{eq:stresstensor}
\ee
which measures the response of the free energy to a change of the wavevectors $k_{1i}$ and $k_{2i}$.
Since the IR and UV regions are AdS$_4$, the entropy behaves as $s\propto T^2$ at low and high temperature, while its coefficient can change across the crossover. At low temperature, the zero-temperature IR geometry fixes the coefficient, $s\simeq c_0T^2$ with $c_0=\frac{64\pi^3}{9}\sqrt{\mathrm{det}\,h_\infty}/a_\infty$. For the solution in \Figref{fig:T0metric}, $c_0=222.56$ with $16\pi G=L=1$, and the numerical entropy follows $c_0T^2$ at low temperature. As shown in \Figsubref{fig:Fcons}{a}, $f_\alpha-f_{0^\circ}$ is positive and increases with $\alpha$, so $P_{\rm iso}=-f$ decreases. This angular dependence becomes small at high temperature, where the horizon approaches the boundary. The average mechanical pressure also contains the lattice stress, which we derive below.

The anisotropic pressure follows from the response of the free energy to a deformation of the boundary metric~\cite{Donos:2013woa,Donos:2015eew}. To see this, we put the theory on the flat metric
\be
ds^2_{\rm bdy}=-dt^2+\gamma_{ij}\,dx^idx^j
\ee
with a constant $\gamma_{ij}$, while we keep the coordinate-dependent sources $\phi_{a1}e^{ik_{a,i}x^i}$ fixed. The total free energy is $F=V\sqrt{\gamma}\,f$, where $V$ is the coordinate area and $\gamma=\mathrm{det}\,\gamma_{ij}$. At fixed temperature, $F=-T\ln Z$ gives the variation in terms of the stress tensor,
\be
\delta F=-T\delta\ln Z=-\frac{1}{2}\int d^2x\,\sqrt{\gamma}\,\langle T^{ij}\rangle\,\delta\gamma_{ij}=-\frac{1}{2}V\sqrt{\gamma}\,\langle T^{ij}\rangle\,\delta\gamma_{ij} .
\ee
On the other hand, using
\be
\delta\sqrt{\gamma}=\frac{1}{2}\sqrt{\gamma}\,\gamma^{ij}\delta\gamma_{ij} ,
\ee
we can write the variation of $F=V\sqrt{\gamma}\,f$ as
\be
\delta F=V\sqrt{\gamma}\Big(\frac{1}{2}f\gamma^{ij}+\frac{\partial f}{\partial\gamma_{ij}}\Big)\delta\gamma_{ij} .
\ee
Comparing the two results, we obtain
\be
\langle T^{ij}\rangle=-f\,\gamma^{ij}-2\frac{\partial f}{\partial\gamma_{ij}}\bigg|_{T}.
\la{eq:Tvar}
\ee
The first term is the isotropic pressure $P_{\rm iso}=-f$. The second term is the lattice stress. Although the coordinate components $k_{a,i}$ are fixed, the physical wavenumbers and the relative angle depend on $\gamma_{ij}$,
\be
k_a^2=\gamma^{ij}k_{a,i}k_{a,j} \quad\text{and}\quad \cos\alpha=\frac{\gamma^{ij}k_{1,i}k_{2,j}}{k_1k_2}.
\la{eq:kgamma}
\ee
Stretching the boundary changes the physical lattice periods, while shearing it changes their relative angle. At fixed scalar sources, $f=f(T,k_1,k_2,\alpha)$, and \Eqref{eq:Tvar} measures the corresponding compression and shear stresses.

To evaluate \Eqref{eq:Tvar}, we differentiate \Eqref{eq:kgamma}. Using $\partial\gamma^{kl}/\partial\gamma_{ij}=-\frac{1}{2}\big(\gamma^{ki}\gamma^{lj}+\gamma^{kj}\gamma^{li}\big)$, we find
\be
\frac{\partial k_a}{\partial\gamma_{ij}}=-\frac{k_a^ik_a^j}{2k_a} \quad\text{and}\quad
\frac{\partial\cos\alpha}{\partial\gamma_{ij}}=-\frac{1}{2}\Big(\hat k_1^i\hat k_2^j+\hat k_2^i\hat k_1^j\Big)+\frac{\cos\alpha}{2}\Big(\hat k_1^i\hat k_1^j+\hat k_2^i\hat k_2^j\Big),
\ee
with $k_a^i=\gamma^{ij}k_{a,j}$ and $\hat k_a=k_a/|k_a|$. Setting $\gamma_{ij}=\delta_{ij}$, $\hat k_1=(1,0)$ and $\hat k_2=(\cos\alpha,\sin\alpha)$, the chain rule gives
\be
\langle T^{xx}\rangle&=-f+k_1\frac{\partial f}{\partial k_1}+k_2\frac{\partial f}{\partial k_2}\cos^2\alpha-\frac{\partial f}{\partial\alpha}\sin\alpha\cos\alpha,\\
\langle T^{yy}\rangle&=-f+k_2\frac{\partial f}{\partial k_2}\sin^2\alpha+\frac{\partial f}{\partial\alpha}\sin\alpha\cos\alpha,\\
\langle T^{xy}\rangle&=k_2\frac{\partial f}{\partial k_2}\sin\alpha\cos\alpha-\frac{\partial f}{\partial\alpha}\sin^2\alpha,
\la{eq:Tthermo}
\ee
where the energy density is $\langle T^{tt}\rangle=E=f+Ts$ and all derivatives are taken at fixed $T$ and fixed scalar sources. The wavenumber derivatives give stresses along the lattice directions, while $\partial f/\partial\alpha$ gives a shear. In the spatial trace $\langle T^{xx}\rangle+\langle T^{yy}\rangle=-2f+\sum_ak_a\,\partial f/\partial k_a$, the explicit angular-derivative terms cancel, although $f$ and its wavenumber derivatives can still depend on $\alpha$. At $\alpha=0$ and $\pi/2$, reflection symmetry gives $\partial f/\partial\alpha=0$ and hence $\langle T^{xy}\rangle=0$.

We evaluate these derivatives from neighboring solutions with shifted $k_1$, $k_2$ or $\alpha$ at fixed $z_h$. Since their temperatures also change, we obtain the derivative at fixed $T$ from
\be
\frac{df}{d\lambda}\bigg|_{z_h}=\frac{\partial f}{\partial\lambda}\bigg|_T-s\,\frac{dT}{d\lambda}\bigg|_{z_h}
\quad\Longrightarrow\quad
\frac{\partial f}{\partial\lambda}\bigg|_T=\bigg(\frac{df}{d\lambda}+s\,\frac{dT}{d\lambda}\bigg)\bigg|_{z_h} \quad\text{for}\quad \lambda\in\{k_1,k_2,\alpha\},
\ee
where we use $\partial f/\partial T=-s$. The derivatives act on the full free energy, including $E_0(k_1,k_2,\alpha)$ at fixed scalar sources. For each set of lattice parameters, the corresponding regular zero-temperature solution fixes this normalization in the same counterterm scheme.

\subsection{Holographic renormalization}
\label{sec:renormal}

\begin{figure}[t]
\centering
\begin{subfigure}[b]{0.48\textwidth}
\centering
\includegraphics[width=\textwidth]{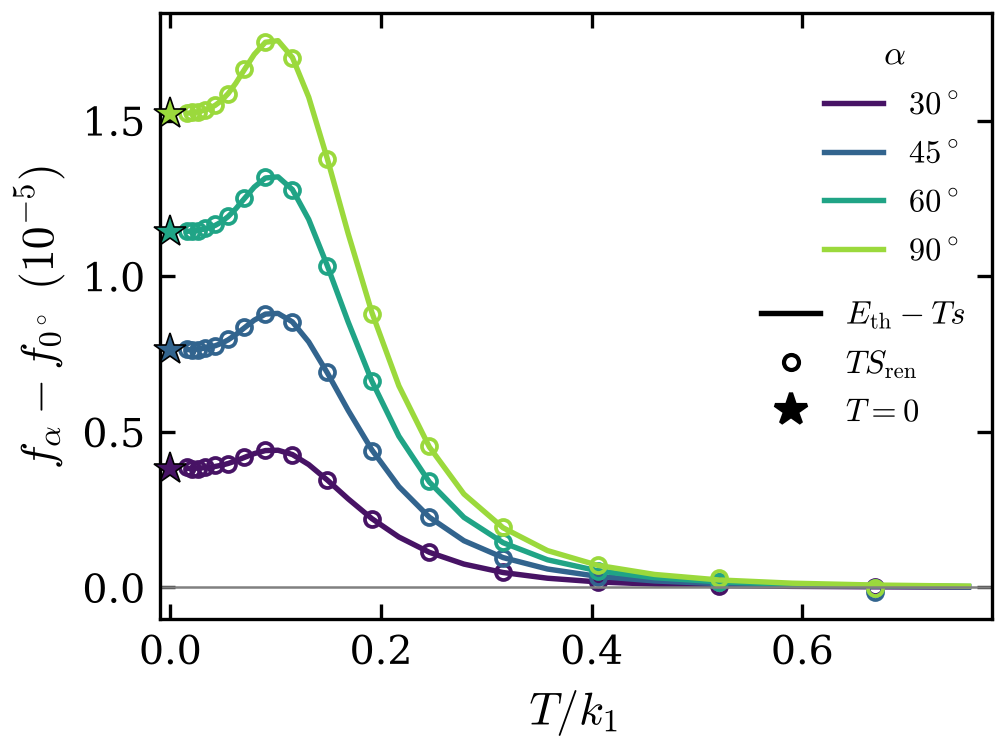}
\caption{$f_\alpha-f_{0^\circ}$}
\label{fig:Fcons_a}
\end{subfigure}
\hfill
\begin{subfigure}[b]{0.48\textwidth}
\centering
\includegraphics[width=\textwidth]{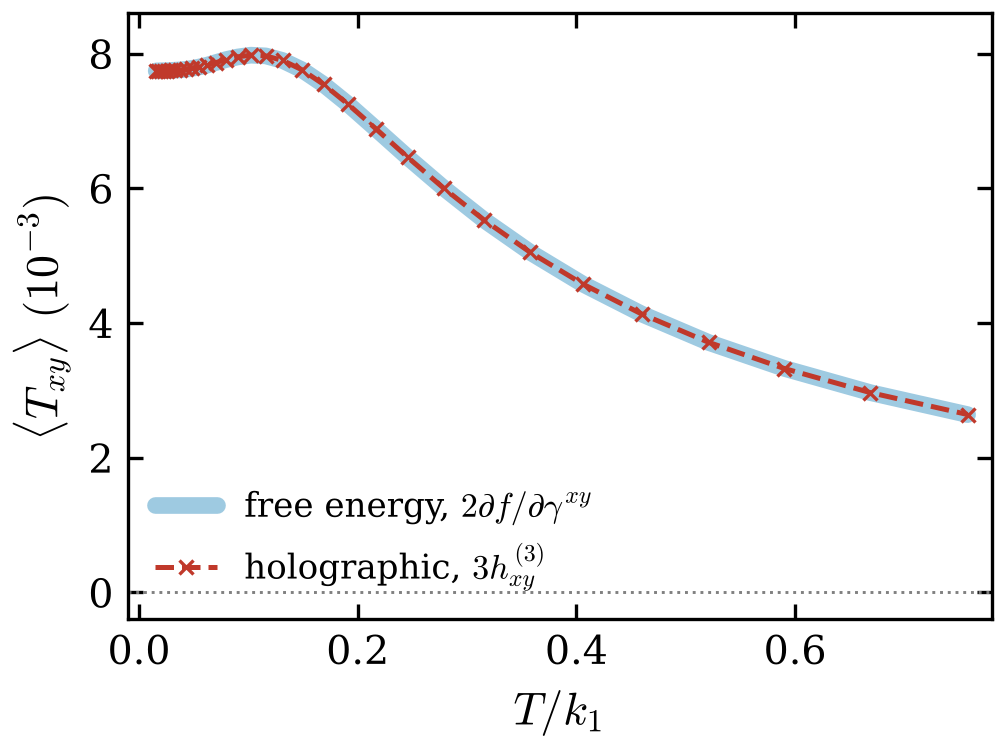}
\caption{$\langle T_{xy}\rangle$}
\label{fig:Fcons_b}
\end{subfigure}
\caption{Free energy and shear stress for $(\phi_{11},\phi_{21})=(0.20,0.15)$, $k_1=1$ and $k_2=0.8$ ($16\pi G=L=1$). (a) Free-energy difference $\Delta f=f_\alpha-f_{0^\circ}$ for $\alpha=30^\circ$, $45^\circ$, $60^\circ$ and $90^\circ$. Lines show the thermodynamic result $f=E_{\rm th}-Ts$, symbols show $TS_{\rm ren}$, and stars denote the $T=0$ solutions. (b) Shear stress $\langle T_{xy}\rangle=3h^{(3)}_{xy}$ from holographic renormalization (dashed line and symbols) at $\alpha=\pi/3$, compared with the free-energy derivative \Eqref{eq:Tthermo} (thick line). The isotropic contribution is zero.}
\label{fig:Fcons}
\end{figure}

We derive the renormalized stress tensor from the counterterm action \Eqref{eq:counterterm}~\cite{Balasubramanian:1999re,deHaro:2000vlm,Skenderis:2002wp}. To do so, we distinguish the cutoff induced metric $\gamma^{(c)}_{\mu\nu}=z_c^{-2}\bar g_{\mu\nu}(z_c)$ from the boundary metric $g^{(0)}_{\mu\nu}=\lim_{z_c\to0}\bar g_{\mu\nu}=\mathrm{diag}(-1,1,1)$, where $\bar g_{\mu\nu}=\mathrm{diag}(-a,h)$. On the cutoff surface $z=z_c$ with the outward normal $n=-z\partial_z$, we have
\be
K=3-\frac{z}{2}\Big(\frac{a'}{a}+\mathrm{tr}\big(h^{-1}h'\big)\Big) \quad\text{and}\quad \mathcal{R}[\gamma^{(c)}]=0 .
\la{eq:Kcut}
\ee
We denote the Brown--York tensor~\cite{Brown:1992br,Balasubramanian:1999re} of $S+S_{\rm ct}$ at the cutoff by $\tau^\mu{}_\nu(z_c)$. With $16\pi G=L=1$, it is
\be
\tau^t{}_t(z_c)&=-z_c\,\mathrm{tr}\big(h^{-1}h'\big)-\sum_a\phi_a\bar\phi_a,\\
\tau^i{}_j(z_c)&=z_c\,\big(h^{-1}h'\big)^i{}_j-z_c\Big(\frac{a'}{a}+\mathrm{tr}\big(h^{-1}h'\big)\Big)\delta^i{}_j-\sum_a\phi_a\bar\phi_a\,\delta^i{}_j,\\
\langle T^\mu{}_\nu\rangle&=\lim_{z_c\to0}z_c^{-3}\,\tau^\mu{}_\nu(z_c).
\la{eq:BY}
\ee
Here the cutoff indices are lowered with $\gamma^{(c)}$, so $\tau_{\mu\nu}=\gamma^{(c)}_{\mu\rho}\tau^\rho{}_\nu$, whereas the boundary indices are lowered with $g^{(0)}$. Therefore, the covariant boundary limit contains $z_c^{-1}$, as in \Eqref{eq:Tren} below. The free-energy density obtained from the renormalized Euclidean on-shell action is
\be
T\,\frac{S^{\rm ren}_E}{V_2}=-\lim_{z_c\to0}\Big[\int_{z_c}^{z_h}dz\,\sqrt{-g}\,\mathcal{L}+\sqrt{-\gamma^{(c)}}\Big(2K-4-\sum_a\phi_a\bar\phi_a\Big)\Big]_{z=z_c},
\la{eq:IEren}
\ee
and the renormalized stress tensor is
\be
\langle T_{\mu\nu}\rangle=\lim_{z_c\to0}z_c^{-1}\,\tau_{\mu\nu}(z_c)= \begin{cases} -3a_3-2\sum_a\phi_{a1}\phi_{a2}, & \mu\nu=tt,\\ 3h^{(3)}_{ij}+2\sum_a\phi_{a1}\phi_{a2}\,\delta_{ij}, & \mu\nu=ij.\end{cases}
\la{eq:Tren}
\ee
Eqs.~\eq{eq:UVconstraint} and \eq{eq:Tren} reproduce the trace Ward identity with the scalar sources, $\langle T^\mu{}_{\mu}\rangle=-E+\langle T^{xx}\rangle+\langle T^{yy}\rangle=2\sum_a\phi_{a1}\phi_{a2}$. At fixed scalar sources and lattice parameters, the first law $dE=T\,ds$ gives the heat-capacity check
\be
dE_{\rm th}=T\,ds \quad\text{or}\quad \frac{d\langle T_{tt}\rangle}{dT}=\frac{dE_{\rm th}}{dT}=T\frac{ds}{dT}=C_v .
\la{consistency:first law}
\ee
By the holographic dictionary~\cite{Witten:1998qj}, the free energy can also be derived from the renormalized on-shell action,
\be
Z=e^{-S_E^{\rm ren}},\quad F=-T\ln Z=T S_E^{\rm ren},\quad\text{and}\quad f=\frac{F}{V_2}=T\,\frac{S_E^{\rm ren}}{V_2} .
\la{consistency:freenenergy}
\ee
In the figure labels, $S_{\rm ren}=S_E^{\rm ren}/V_2$, where $V_2$ is the area in the fixed flat boundary frame, and $E$, $f$ and $s$ are densities per unit area. Here $E_{\rm th}$ and $E_{\rm HR}=\langle T_{tt}\rangle$ denote the energy densities from thermodynamics and from holographic renormalization in the same counterterm scheme. For the benchmark with $\alpha=\pi/3$, the three free energies $f=E_{\rm th}-Ts$, $f=TS_{\rm ren}$ and $f=E_{\rm HR}-Ts$ agree over the full temperature range, and their differences normalized by $|E|+Ts$ are at most $4\times10^{-7}$. The same bound holds for $E$, and the heat-capacity check gives $|dE_{\rm HR}/dT\,/\,(T\,ds/dT)-1|\le4\times10^{-5}$. At low temperature, both determinations reproduce $(E-E_0)/T^3\to2c_0/3$ and $-(f-f_0)/T^3\to c_0/3$, as expected from $s\simeq c_0T^2$. In \Figsubref{fig:Fcons}{b}, we compare the shear stress obtained by holographic renormalization with the free-energy derivative \Eqref{eq:Tthermo}. Their difference normalized by $|E|+Ts$ is at most $1.3\times10^{-5}$, which lies within the finite-difference error of $\partial f/\partial\gamma^{ij}$. These comparisons check the thermodynamic consistency of the solutions.

\subsection{Stress tensor and conductivity axes}
\label{sec:misalign}

The temperature-dependent twist in \Figref{fig:thermotwist} has a direct interpretation in terms of the boundary stress tensor. Lowering the indices in \Eqref{eq:Tvar} with $\gamma_{ij}$ and using $\partial/\partial\gamma_{ij}=-\gamma^{ik}\gamma^{jl}\,\partial/\partial\gamma^{kl}$ together with \Eqref{eq:stresstensor}, we can rewrite the stress tensor as
\be
P_{ij}=\langle T_{ij}\rangle=-f\,\gamma_{ij}+2\frac{\partial f}{\partial\gamma^{ij}}\bigg|_{T}=P_{\rm iso}\delta_{ij}+\Pi_{ij}^L ,
\ee
where $P_{ij}$ is the mechanical pressure tensor. Its anisotropic part is equal to that of $\Pi_{ij}^L$. We denote the angle of the principal axis of $\langle T_{ij}\rangle$ by $\theta_T$. Since the scalar contribution in \Eqref{eq:Tren} is proportional to $\delta_{ij}$, \Eqref{eq:Tren} gives $\theta_T=\theta_{UV}$ whenever this anisotropic part is nonzero. Therefore, the stress--horizon misalignment $\theta_{\rm hor}-\theta_T$ is equal to the radial endpoint twist in \Figref{fig:thermotwist}. For the same benchmark, the angles obtained from the free-energy derivatives and from holographic renormalization agree within $0.015^\circ$.

The horizon axes also appear in a boundary observable. To see this, we add a probe Maxwell field with the action $-\frac{1}{4g^2}\int d^4x\sqrt{-g}\,F_{\mu\nu}F^{\mu\nu}$ at zero chemical potential. Since the background is neutral, the linear current fluctuations do not mix with the metric and scalar fluctuations, and the DC conductivity is given by the horizon data~\cite{Iqbal:2008by,Donos:2014cya,Khimphun:2016ikw}. For the metric ansatz \Eqref{eq:metric ansatz}, the factors of $z_h$ cancel in two spatial dimensions, and we find
\be
\sigma^{ij}_{\rm DC}=\frac{1}{g^2}\sqrt{\mathrm{det}\,h_h}\;h_h^{ij} ,
\la{eq:sigmaDC}
\ee
where $h_h^{ij}$ is the inverse of $h_{h,ij}$. Therefore, the principal axes of $\sigma^{ij}_{\rm DC}$ are those of the horizon metric, and the larger conductivity lies along the minor axis of $h_{h,ij}$. For the benchmark, the relative eigenvalue splitting of $h_{h,ij}$, and hence of $\sigma_{\rm DC}$, is about $0.5\%$ for $T/k_1\lesssim0.1$. Combined with $\theta_T=\theta_{UV}$, this implies that the angle between the principal axes of the boundary stress tensor and those of the DC conductivity is equal to the radial twist $\Delta\theta(T)=\theta_{\rm hor}-\theta_{UV}$, up to the $90^\circ$ exchange of the major and minor axes. As $T\to0$, the horizon moves into the IR region and the conductivity axes approach those of $h_{\infty,ij}$. As a result, the radial twist of the bulk geometry appears as a temperature-dependent misalignment between two boundary response tensors, which follows \Figref{fig:thermotwist}.

For the oblique benchmark, the misalignment approaches $13.45^\circ$ as $T\to0$, reaches about $14.5^\circ$ near $T/k_1\simeq0.055$, and vanishes at high temperature. At $\alpha=\pi/2$, reflection symmetry fixes a common pair of principal directions but not the ordering of the eigenvalues. Therefore, an eigenvalue crossing can exchange the selected axes by $90^\circ$ without a continuous rotation. For the rectangular benchmark with the same sources and wavenumbers, no such eigenvalue crossing occurs in the temperature range studied, so the selected axes do not change. Its misalignment is below $4\times10^{-11}$ degrees in the holographic calculation and is consistent with zero within the finite-difference error of the free-energy calculation.

\FloatBarrier

\section{Discussion}
\label{sec:Discussion}

In this paper, we constructed zero-temperature flows and finite-temperature black branes sourced by two non-orthogonal Q-lattices with unequal wavenumbers. On the zero-temperature branch, the geometry returns to AdS$_4$ with the same radius, while its spatial principal axes rotate along the radial direction. This branch is generically isolated, and the scalars do not condense at either end of the flow, although we have not excluded other branches with a different IR. At leading quadratic order in the sources, the UV and IR weights $\phi_{a1}^2k_a$ and $\phi_{a1}^2/k_a^2$ give a parameter-free prediction of the twist. For sources small compared with the wavenumbers, this prediction agrees with the numerical solutions within about $0.3^\circ$ for twists up to $50^\circ$, as shown in \Figsubref{fig:twist_source_k}{b} and \Figsubref{fig:twist_alpha_tan}{a}. For larger sources, the deviation from this prediction is the quartic correction to the weights, which we compute analytically and which describes the numerical twist at fixed source ratio, as shown in \Figsubref{fig:twist_alpha_tan}{b}. Reflection symmetry fixes a common pair of nonrotating axes, while generic oblique source data allow a continuous rotation.

For the weakly anisotropic benchmark, the three-direction estimates of the entropic $c$-function of Chu and Giataganas~\cite{Chu:2019uoh} and of the heavy-operator two-point function follow the UV-to-IR rotation of the metric within the quoted accuracy. On the other hand, the strip entanglement entropy keeps contributions from intermediate depths, and its estimated orientation changes by $8.23^\circ$ for the metric twist of $13.45^\circ$. Higher angular harmonics can make these three-direction estimates differ from the exact extrema of the angular dependence.

At finite temperature, the stress tensor obtained by holographic renormalization agrees with the one derived from the free energy. Its axis coincides with that of the UV metric anisotropy, so its misalignment with the horizon axis measures the radial endpoint twist. For the two benchmarks studied here, this angle vanishes at high temperature, approaches the zero-temperature twist as $T\to0$, and reaches its maximum at an intermediate temperature $T/k_1\simeq0.055$, namely $14.53^\circ$ for $(\phi_{11},\phi_{21})=(0.20,0.15)$ and $9.35^\circ$ for $(0.20,0.30)$. At leading order in the sources, replacing the zero-temperature weights by $\phi_{a1}^2k_a^2\,\mathcal I(k_ar_h)$ and $\phi_{a1}^2k_a^2\,\mathcal G(k_ar_h)$ reproduces this temperature dependence without free parameters. For these benchmarks, the twist first grows because the horizon weight responds to temperature $29/2$ times more strongly than the UV weight, and it decays as $T^{-2}$ once the horizon cuts off both scalar profiles. For the rectangular benchmark with $\alpha=\pi/2$, the misalignment vanishes, and no eigenvalue crossing occurs. Since the DC conductivity of a probe Maxwell field at zero density follows the horizon axes, this twist can be read in the boundary theory as the angle between the principal axes of the stress tensor and those of the DC conductivity.

A direct extension of this work is the full transport response. The optical conductivity $\sigma_{ij}(\omega)$ of the probe Maxwell field follows from linear perturbations, and it would give the frequency dependence of the transport axes. At finite density, we need a backreacting gauge field with $\mu\neq0$ and coupled current and momentum fluctuations, where the lattices provide momentum relaxation. The resulting angle-resolved response could be compared with that of monoclinic and nematic materials~\cite{Schubert:2016,Wu:2017}. Other extensions include additional lattice modes and scalars with different scaling dimensions. For example, three modes with equal amplitudes and wavenumbers, separated by the angle $\pi/3$, give a hexagonal lattice. By Neumann's principle, its symmetric second-rank response tensors are isotropic, so unequal amplitudes or wavenumbers are needed to allow a twist in this construction.

\section*{Acknowledgments}

AI was used as an auxiliary tool for language editing, literature searches, and preliminary algebraic cross-checks during manuscript preparation. The authors also independently verified the numerical calculations and scientific conclusions and take full responsibility for the manuscript. This work was supported by the National Research Foundation of Korea (NRF) grant funded by the Korea government (MSIT) (No.~RS-2026-25473667).

\appendix

\section{Black brane at quadratic order}
\label{app:pert}

In this appendix, we give the isotropic part of the quadratic-order solution of Sec.~\ref{sec:thermotwist}. We use the ansatz \Eqref{eq:BBschw} with $16\pi G=L=1$, and count $\phi_a=O(\epsilon)$ and $\chi,\delta B,H_{ij}=O(\epsilon^2)$. At order $\epsilon^2$, the Einstein equations have five nontrivial components, $tt$, $rr$, $xx$, $yy$ and $xy$. The difference of the $tt$ and $rr$ components gives
\be
\chi'=r\sum_a\phi_a'^2,\qquad\chi(0)=0,
\la{eq:chiO2}
\ee
where the boundary condition fixes the normalization of time at the boundary. The spatial trace gives a first-order equation for $\delta B$,
\be
\Big(\frac{\delta B}{r^3}\Big)'=\frac{1}{r^3}\Big[\frac r2\sum_ak_a^2\phi_a^2-\frac1r\sum_a\phi_a^2+\frac b2\,\chi'\Big],\qquad\delta B(r_h)=0,
\la{eq:dFO2}
\ee
so that $\delta B(r)=-r^3\int_r^{r_h}dr'\,[\cdots]/r'^3$, where the dots denote the bracket. Near the boundary, $\delta B\simeq\frac12\sum_a\phi_{a1}^2r^2$, and the boundary metric stays flat. The traceless spatial components give \Eqref{eq:HBB}. The $tt$ and $rr$ components are then satisfied separately by the Bianchi identity.

In this gauge, $\det(\delta_{ij}+H_{ij})=1+O(\epsilon^4)$, so the entropy density is
\be
s=\frac{1}{4Gr_h^2}
\la{eq:sO2}
\ee
at this order. The temperature follows from $B'(r_h)$ and $\chi(r_h)$. Evaluating \Eqref{eq:dFO2} at the horizon, we obtain
\be
4\pi r_hT=\Big[3+\sum_a\phi_a(r_h)^2\Big(1-\frac12k_a^2r_h^2\Big)\Big]e^{-\chi(r_h)/2}.
\la{eq:TO2}
\ee
Together, Eqs.~\eq{eq:sO2} and \eq{eq:TO2} give $s(T)$ to quadratic order in the sources.

\section{Weights at quartic order}
\label{app:quartic}

In this appendix, we give the zero-temperature weights to fourth order in the sources, which we use in \Figsubref{fig:twist_alpha_tan}{b}. We extend the expansion of Sec.~\ref{sec:twist} around pure AdS$_4$ to fourth order in the sources. Regularity in the IR excludes the $z^3$ modes, so the expansion is unique order by order. At this order, the product $\phi_{11}^2\phi_{21}^2$ also sources a term along $\boldsymbol k_1\boldsymbol k_2^{\rm T}+\boldsymbol k_2\boldsymbol k_1^{\rm T}$, that is, along the bisector of the two wavevectors. We therefore decompose the anisotropic part of a symmetric tensor $X_{ij}$ as
\be
X_{ij}\supset X_{11}k_{1,i}k_{1,j}+X_{22}k_{2,i}k_{2,j}+X_{12}\big(k_{1,i}k_{2,j}+k_{2,i}k_{1,j}\big),
\ee
and define the weights $W_1=k_1^2X_{11}$, $W_2=k_2^2X_{22}$ and $W_{12}=2k_1k_2X_{12}$. With $\boldsymbol k_1=k_1(1,0)$ and $\boldsymbol k_2=k_2(\cos\alpha,\sin\alpha)$, the principal axis is
\be
\tan(2\theta)=\frac{W_2\sin2\alpha+W_{12}\sin\alpha}{W_1+W_2\cos2\alpha+W_{12}\cos\alpha},
\la{eq:tan2theta4}
\ee
which reduces to \Eqref{eq:tan2theta} when $W_{12}=0$.

For $\theta_{UV}$, we take $X_{ij}=h^{(3)}_{ij}$. With $c=\cos\alpha$, the weights are
\be
W_1^{UV}&=\frac{k_1\phi_{11}^2}{3}-\frac{\phi_{11}^4}{48k_1}+\phi_{11}^2\phi_{21}^2\,\frac{k_1\big[(4k_1k_2+k_2^2)c^2-2k_1^2-6k_1k_2-k_2^2\big]}{24(k_1+k_2)^4},\nonumber\\
W_2^{UV}&=\frac{k_2\phi_{21}^2}{3}-\frac{\phi_{21}^4}{48k_2}+\phi_{11}^2\phi_{21}^2\,\frac{k_2\big[(k_1^2+4k_1k_2)c^2-k_1^2-6k_1k_2-2k_2^2\big]}{24(k_1+k_2)^4},\\
W_{12}^{UV}&=-\phi_{11}^2\phi_{21}^2\,\frac{c\,k_1k_2}{6(k_1+k_2)^3}.\nonumber
\ee
For $\theta_{IR}$, we take $X_{ij}=h_{\infty,ij}-\delta_{ij}$, and obtain
\be
W_1^{IR}&=\frac{\phi_{11}^2}{4k_1^2}-\frac{3\phi_{11}^4}{512k_1^4}+\phi_{11}^2\phi_{21}^2\,\frac{M_1c^2-M_0}{32k_1^2k_2^2(k_1+k_2)^7},\nonumber\\
W_2^{IR}&=W_1^{IR}\big|_{1\leftrightarrow2},\qquad W_{12}^{IR}=-\phi_{11}^2\phi_{21}^2\,\frac{5c\,k_1k_2}{4(k_1+k_2)^6},
\ee
with
\be
M_1&=69k_1^4k_2^3+108k_1^3k_2^4+78k_1^2k_2^5+28k_1k_2^6+4k_2^7,\nonumber\\
M_0&=k_1^7+7k_1^6k_2+25k_1^5k_2^2+74k_1^4k_2^3+81k_1^3k_2^4+59k_1^2k_2^5+21k_1k_2^6+3k_2^7.
\ee
The quadratic terms reproduce the weights $\phi_{a1}^2k_a$ and $\phi_{a1}^2/k_a^2$ of Sec.~\ref{sec:twist}, up to a factor that is common to both lattices at each end and drops out of the angle. The quartic terms change both axes. For the benchmark with $k_2=0.8$, they rotate the UV and IR axes by $-0.03^\circ$ and $-0.04^\circ$, respectively. For $k_1=k_2$ and $\phi_{21}/\phi_{11}=1.5$ in \Figsubref{fig:twist_alpha_tan}{b}, the rotation of the IR axis is about seven times larger than that of the UV axis. For $k_1=k_2$, the quadratic terms give the same ratio at both ends, and the twist starts at the quartic order through both the $\phi_{a1}^4$ terms and the mixed terms.

\end{document}